\documentclass[
    aps,
    10pt,
    twocolumn,
    pra,
    superscriptaddress,
    longbibliography,
    nofootinbib
]{revtex4-2}

\usepackage{graphicx,color,xcolor,physics}
\usepackage[
    colorlinks=true,
    urlcolor=blue,
    linkcolor=blue,
    citecolor=blue,
    breaklinks,
]{hyperref}

\usepackage{microtype}
\usepackage{graphicx}
\usepackage{dcolumn}
\usepackage{amsmath, amssymb, amsthm}
\usepackage{bm}
\usepackage{bbm}
\usepackage{diagbox}
\usepackage{slashed}
\usepackage{enumerate}
\usepackage{subfigure}
\usepackage{framed}
\usepackage{tabularx}
\usepackage[normalem]{ulem}
\usepackage{booktabs}
\usepackage{array}
\usepackage{soul}
\usepackage{tikz}
\usepackage{pgfplots}
\pgfplotsset{compat=1.15}
\hypersetup{colorlinks=true}

\newcommand{\secheading}[1]{\section{#1}}

\theoremstyle{plain}
\newtheorem{theorem}{Theorem}[section]
\newtheorem{proposition}[theorem]{Proposition}
\newtheorem{lemma}[theorem]{Lemma}

\theoremstyle{definition}

\usetikzlibrary{positioning}
\usetikzlibrary{decorations,arrows}
\usetikzlibrary{decorations.pathreplacing}
\usetikzlibrary{calc, shapes.geometric}
\usetikzlibrary{chains, scopes, positioning, backgrounds, shapes, fit, shadows, calc, arrows.meta}
\usetikzlibrary{decorations.markings}

\definecolor{darkblue}{rgb}{0.,0.,0.4}
\definecolor{darkred}{rgb}{0.5,0.,0.}
\definecolor{darkviolet}{rgb}{0.333,0.102,0.545}

\definecolor{lineA}{RGB}{0,20,80}
\definecolor{lineB}{RGB}{0,100,80}
\tikzset{
  aline/.style={lineA,line width=0.9pt,line cap=round},
  bline/.style={lineB,line width=0.9pt,line cap=round},
  gap/.style={white,line width=3.6pt,line cap=butt},
  marr/.style={postaction={decorate,decoration={markings,mark=at position #1 with {\arrow{Stealth[length=4pt,width=3.2pt]}}}}},
  enddot/.style={circle,fill=lineA,inner sep=0pt,minimum size=3.4pt}
}

\newcommand{\principle}[2]{
  \begin{center}
  \setlength{\fboxsep}{6pt}
  \fbox{\parbox{\dimexpr\columnwidth-2\fboxsep-2\fboxrule}{
    {\centering\textbf{#1}\par}
    \vspace{3pt}
    \emph{#2}
  }}
  \end{center}}

\newcommand{\cB}{\mathcal{B}}
\newcommand{\cC}{\mathcal{C}}
\newcommand{\cD}{\mathcal{D}}
\newcommand{\cE}{\mathcal{E}}
\newcommand{\cG}{\mathcal{G}}
\newcommand{\cH}{\mathcal{H}}

\newcommand{\cM}{\mathcal{M}}

\newcommand{\cT}{\mathcal{T}}

\newcommand{\cZ}{\mathcal{Z}}
\newcommand{\CC}{\mathbb{C}}

\newcommand{\ZZ}{\mathbb{Z}}

\renewcommand{\ker}{\mathrm{ker}\,}
\newcommand{\im}{\mathrm{im}\,}
\newcommand{\coker}{\mathrm{coker}\,}
\newcommand{\Rep}{\mathrm{Rep}}

\newcommand{\Inv}{\mathrm{Inv}}
\newcommand{\Aut}{\mathrm{Aut}}
\newcommand{\Pic}{\mathrm{Pic}}
\newcommand{\Cl}{\mathrm{Cl}}
\newcommand{\sVec}{\mathrm{sVec}}

\begin{document}
\title{Fractionalized Excitations in Gapless Topological Phases}

\author{Francisco Divi}
\affiliation{Perimeter Institute for Theoretical Physics, Waterloo, Ontario N2L 2Y5, Canada}
\affiliation{Department of Physics and Astronomy, University of Waterloo, Waterloo, Ontario N2L 3G1, Canada}

\author{Dominic V. Else}
\affiliation{Perimeter Institute for Theoretical Physics, Waterloo, Ontario N2L 2Y5, Canada}

\begin{abstract}

Both gapped and gapless phases of matter can host fractionalized excitations which can exhibit exotic braiding statistics and fractional quantum numbers. 
While a general treatment of fractionalization has been developed for gapped topological phases in two spatial dimensions, it does not apply to gapless systems. 
In this paper, we develop a general theory of fractionalization in gapless phases of matter (or quantum critical points) in two spatial dimensions, based on the mathematical formalism of premodular tensor categories. 
We find that there can actually be three different classes of fractionalized excitations, which we call types I, II, and III, with type I being gapless, and types II and III being gapped.
Only type II exists in gapped topological phases.
We show that all three types can carry fractional quantum numbers under microscopic symmetries, and give the general classification of such symmetry fractionalization. 
Finally, we discuss close parallels with properties of mixed-state topological phases.
\end{abstract}

\maketitle

\section{Introduction}

One of the most important concepts in modern condensed matter physics is \emph{fractionalization}~\cite{Laughlin, PSG_XG_Wen, Vison_Senthil_Fisher}. It is impossible to create an isolated fractionalized excitation locally; instead one must create them in pairs and then move them apart. Due to their fractionalized nature, such excitations can have many exotic properties, including anyonic braiding statistics in (2+1)-D, and carrying fractional charges or projective representations of microscopic symmetries~\cite{symmetry_fractionalization_defects_gauging, Symmetry_Fractionalization_Essin_Hermele, anomalies_and_symmetry_fractionalization, Line_defect_quantum_numbers, Symmetry_fractionalization_without_1_form, Symmetry_fractionalization_spin_models, Fermionic_symmetry_fractionalization_Bulmash_Barkeshli}.

If one focusses specifically on \emph{gapped} topological phases, a beautiful general and systematic theory of fractionalization has been developed in the past few decades in (2+1)-D~\cite{XGWen2017:zoo} (and to some extent in higher dimensions~\cite{4d_bosonic_to, 4d_general_to}). In (2+1)-D, this is epitomized by the classification of gapped topological orders by modular tensor categories (MTCs), which encode the fractionalized quasiparticle excitations---the anyons---together with their fusion and braiding structure~\cite{Kitaev_2006}. The theory of ``symmetry fractionalization'' (i.e.\ fractional charges or projective representations carried by fractional excitations) has also been put on a systematic footing~\cite{symmetry_fractionalization_defects_gauging, Symmetry_Fractionalization_Essin_Hermele}.

However, fractionalization is also clearly a feature of many gapless phases. In this context, fractionalization is often studied from the point of view of parton constructions of exotic phases of matter~\cite{PSG_XG_Wen, Savary_1601}, but this is ad hoc and unsystematic, since multiple parton constructions could correspond to the same phase, while some phases of matter might not be accessible by parton constructions at all. 

In this paper, we seek to develop a systematic approach to fractionalization in gapless quantum many-body systems in (2+1)-D, such as gapless phases or quantum critical points, in a similarly systematic way to the (2+1)-D gapped classification. We argue that the natural way to think about fractionalization is in terms of the emergent 1-form symmetries~\cite{Gaiotto_2015}, and from the topological properties of these, we derive the entire structure of fractionalized excitations. Unlike in the gapped case, these fractionalized excitations can come in three different kinds, type-I, type-II and type-III, with type-I being gapless and type-II and type-III being gapped. Moreover, as in the gapped case, they can carry fractional charges or projective representations under the microscopic symmetries.

The paper is organized as follows. We begin in Sec.~\ref{sec:preliminaries} with a preliminary discussion of emergent 1-form symmetries in gapped and gapless phases, and a concrete example illustrating new properties that fractional excitations can have in the latter. In particular, they can themselves be gapless. The \emph{Endpoint Completeness Principle}, which we introduce and argue for in Sec.~\ref{sec:endability}, determines when this happens. Building on it, we describe in Sec.~\ref{sec:fractional_excitations} the three kinds of fractional excitations that can exist in gapless phases in (2+1)-D, and discuss their properties. In the presence of a microscopic symmetry, these excitations can carry fractional quantum numbers; we develop the corresponding theory of symmetry fractionalization in Sec.~\ref{sec:symmetry_fractionalization} and treat the general case in Appendix~\ref{app:symmetry_fractionalization}. Lastly, we discuss close parallels with mixed state topological phases in Sec.~\ref{sec:relation_mixed_state}.

\section{Preliminaries}\label{sec:preliminaries}

\subsection{A minimal illustrative example}

In this section, we introduce our main workhorse example that we will return to repeatedly throughout the paper.

Specifically, we consider a so-called ``gapless $\mathbb{Z}_2$ spin liquid'', realized for instance in the gapless phase of the exactly solvable Kitaev honeycomb model~\cite{Kitaev_2006}. This state can be described by starting with a gapless free fermion and then gauging fermion parity, which yields a theory that can be realized in a purely bosonic or spin system~\cite{Exact_bosonization_in_2d}. The corresponding field theory that describes the IR physics is 
\begin{equation}\label{eq:field_theory_gapless_spin_liquid}
     \mathcal{L} = i \bar \psi \slashed D_A\psi + \frac{2}{2\pi} \,B \,dA, 
\end{equation}
where $\psi$ is a massless Dirac fermion, and $A$ and $B$ are dynamical $\mathrm{U}(1)$ gauge fields. The second term enforces flatness of $A$ and restricts its holonomies to be $\ZZ_2$ valued~\cite{coupling_a_QFT_to_a_TQFT}. 

Crucially, the gapless $\ZZ_2$ spin liquid has two qualitatively distinct fractionalized excitations. On the one hand, we have the fermion which survives the gauging, but only as an emergent ``fractionalized'' excitation: it can only be created and annihilated in pairs, much like the emergent anyons of a gapped topological phase. The crucial new ingredient is that this excitation is \emph{gapless}. On the other hand, we have the $\mathbb{Z}_2$ flux, or ``vison'', which can also only be created in pairs at the endpoints of an open Wilson line of $B$, but is instead \emph{gapped}~\cite{Vison_Senthil_Fisher}. 

\subsection{Summary of the approach}

How should we go about extending the classification of fractionalized excitations in gapped topological phases to the gapless case? The key insight is the following. The most physically direct interpretation of the modular tensor category (MTC) classification of (2+1)-D topological orders is that the MTC describes the gapped anyons and their fusion and braiding structure. However, there is another interpretation which is by now fairly well known: the MTC describes the emergent 1-form symmetries of the topological quantum field theory (TQFT) that describes the infra-red (IR) limit of the topological phase (if there are non-Abelian anyons, these correspond to \emph{non-invertible} 1-form symmetries)~\cite{Gaiotto_2015, Hsin_2019, schafer2024ictp, shao2024whatsundonetasilectures, cordova2022snowmasswhitepapergeneralized}. This suggests a natural extension to the gapless case, as follows. The IR limit of a gapless quantum many-body system should be governed by some scale-invariant QFT; unlike the gapped case this QFT is not expected to be topological. However, it can still have emergent 1-form symmetries. The idea is that we should characterize the ``gapless topological order'' via these emergent 1-form symmetries. The important question, which we intend to address in this paper, is what physical statements this implies about the topological structure of the excitations, analogously to the statements about anyons in the gapped case.

\subsection{Review of 1-form symmetries}\label{sec:review_1_form_symmetries}

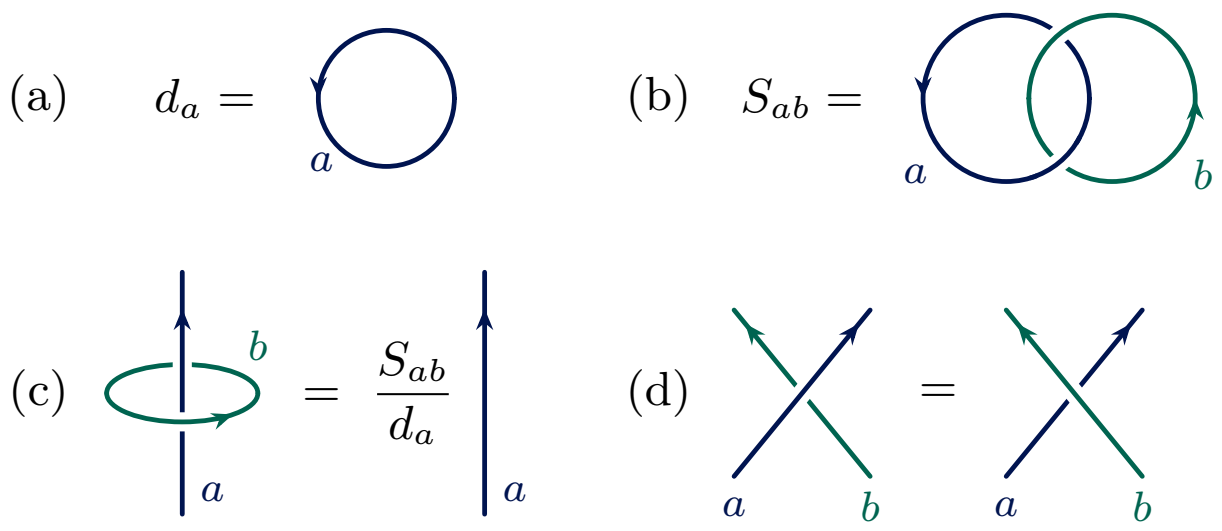
\begin{figure}[t]
\centering
\begin{tikzpicture}[x=1cm,y=1cm,lab/.style={font=\footnotesize,inner sep=1pt}]
    \node[font=\small] at (-0.75,0) {(a)};
  \begin{scope}[shift={(0,0)}]
    \node at (0.35,0) {$d_a = $};
    \draw[aline,marr=0.5] (1.55,0) ++(0:0.45) arc[start angle=0,end angle=360,radius=0.45];
    \node[lab,lineA] at (1.12,-0.42) {$a$};
  \end{scope}
  
    \node[font=\small] at (3.35,0) {(b)};
    \node at (4.3,0) {$S_{ab} = $};
\begin{scope}[shift={(6,0)}]
    \def\hr{0.55}
    \draw[aline,marr=0.5] (-0.35,0) ++(0:\hr) arc[start angle=0,end angle=360,radius=\hr];
    \draw[gap] (0.35,0) ++(112:\hr) arc[start angle=112,end angle=147,radius=\hr];
    \draw[bline,marr=0.5] (0.35,0) ++(180:\hr) arc[start angle=180,end angle=540,radius=\hr];
    \draw[gap] (-0.35,0) ++(-68:\hr) arc[start angle=-68,end angle=-33,radius=\hr];
    \draw[aline] (-0.35,0) ++(-73:\hr) arc[start angle=-73,end angle=-28,radius=\hr];
    \node[lab,lineA] at (-0.95,-0.5) {$a$};
    \node[lab,lineB] at (0.95,-0.5) {$b$};
   \end{scope}

  \begin{scope}[shift={(0,-1.95)}]
    \node[font=\small] at (-0.75,0) {(c)};
    
    \begin{scope}[shift={(0.2,0)}]
      \draw[bline] (0.5,0) arc[start angle=0,end angle=180,x radius=0.5,y radius=0.19];
      \draw[gap] (0,0.02) -- (0,0.4);
      \draw[aline,marr=0.85] (0,-0.8) -- (0,0.8);
      \draw[gap] (250:0.5 and 0.19) arc[start angle=250,end angle=290,x radius=0.5,y radius=0.19];
      \draw[bline,marr=0.8] (-0.5,0) arc[start angle=180,end angle=360,x radius=0.5,y radius=0.19];
      \node[lab,lineA] at (0.2,-0.65) {$a$};
      \node[lab,lineB] at (0.5,0.32) {$b$};
    \end{scope}
    
    \node at (1.5,0) {$=~\dfrac{S_{ab}}{d_a}$};
    \draw[aline,marr=0.85] (2.2,-0.8) -- (2.2,0.8);
    \node[lab,lineA] at (2.4,-0.65) {$a$};
  \end{scope}
  
  \begin{scope}[shift={(3.7,-1.95)}]
    \node[font=\small] at (-0.35,0) {(d)};
    \begin{scope}[shift={(0.6,0)}]
      \draw[bline,marr=0.92] (0.45,-0.55) -- (-0.45,0.55);
      \draw[gap] (-0.18,-0.22) -- (0.18,0.22);
      \draw[aline,marr=0.92] (-0.45,-0.55) -- (0.45,0.55);
      \node[lab,lineA] at (-0.45,-0.75) {$a$};
      \node[lab,lineB] at (0.45,-0.75) {$b$};
    \end{scope}
    \node at (1.5,0) {$=$};
    \begin{scope}[shift={(2.4,0)}]
      \draw[aline,marr=0.92] (-0.45,-0.55) -- (0.45,0.55);
      \draw[gap] (0.18,-0.22) -- (-0.18,0.22);
      \draw[bline,marr=0.92] (0.45,-0.55) -- (-0.45,0.55);
      \node[lab,lineA] at (-0.45,-0.75) {$a$};
      \node[lab,lineB] at (0.45,-0.75) {$b$};
    \end{scope}
  \end{scope}
\end{tikzpicture}
\caption{Conventions for topological lines. (a) An unknotted loop of $a$ evaluates to its quantum dimension $d_a$. (b) The amplitude of the Hopf link of the lines $a$ and $b$ defines the $S$-matrix element $S_{ab}$. (c) Within any larger configuration, a loop of $b$ enclosing a line of type $a$ may be removed at the cost of a factor $S_{ab}/d_a$. (d) The line $a$ braids trivially with $b$ if the two crossings agree, that is, if passing one line through the other leaves every amplitude unchanged.}
\label{fig:S_matrix}
\end{figure}

Let us first recall the definition of 1-form symmetry in a (2+1)-D QFT~\cite{Gaiotto_2015}. In the space-time picture, it refers to topological one-dimensional defects (henceforth, ``topological lines'') that can be inserted into correlation functions along closed curves in space-time. ``Topological'' here means that correlation functions are unaffected by continuous deformations of these lines, provided they do not cross any other insertion. It follows that the amplitude of a configuration of topological lines depends only on how the lines are linked and knotted, and it can be computed from their fusion and braiding rules. Two such amplitudes will be central in what follows: an unknotted loop of $a$ evaluates to the quantum dimension of $a$, $d_a \geq 1$, and the Hopf link of $a$ and $b$ evaluates to the $S$-matrix element $S_{ab}$~\cite{drinfeld2010braided}, as depicted in Fig.~\ref{fig:S_matrix}(a) and (b), respectively.

Throughout, we restrict ourselves to bosonic theories with finitely many 1-form symmetries, in which case the full fusion and braiding structure is precisely characterized by a premodular tensor category\footnote{More precisely, for unitary QFTs we should consider \emph{unitary} premodular tensor categories. In this paper, when we refer to preMTCs and MTCs, we will always assume unitarity.} (preMTC)~\cite{drinfeld2010braided}, which is a generalization of MTC that drops the modularity condition (we will review what this means below).  Note, however, that gapless phases, unlike gapped phases, can also have \emph{continuous} 1-form symmetries, a well-known example being Maxwell theory in (3+1)-D, which has ``fractionalized'' electric and magnetic charges associated with a $\mathrm{U}(1) \times \mathrm{U}(1)$ 1-form symmetry. Systematically formulating the theory of fractionalization in such systems will certainly be interesting to explore in the future, but we will not attempt it here.

In addition to the space-time picture, we will also find it convenient to use the purely spatial interpretation of 1-form symmetries. In this interpretation, 1-form symmetries correspond to \emph{operators} that act in the Hilbert space of the QFT, and depend on closed curves in space. These operators satisfy a topological deformation property: if two curves can be continuously deformed into one another, then the corresponding 1-form symmetry operators are \emph{exactly the same operator}\footnote{These 1-form symmetry operators are to be distinguished from ``non-topological 1-form symmetries'', sometimes considered in the context of lattice models, which do not satisfy the topological deformation property.}. An immediate consequence of this is that every local operator commutes with the symmetry operator. In particular, this implies that the Hamiltonian commutes with the 1-form symmetry operators, justifying the ``symmetry'' terminology.

We emphasize that, at this stage, fusion and braiding are purely formal properties of the topological lines/symmetry operators. Their relation to physical fractionalized excitations will be discussed below.

\subsection{Modularity and lack thereof}\label{sec:modularity}

A peculiarity of (2+1)-D is that the objects charged under a 1-form symmetry are themselves line operators, and the symmetry acts on them by linking as depicted in Fig.~\ref{fig:S_matrix}(c). A topological line $a$ is called \emph{transparent} if it is not charged under the 1-form symmetry, that is, if it braids trivially with all other topological lines $b$. Formally, $a$ braids trivially with $b$ if the move in Fig.~\ref{fig:S_matrix}(d), consisting of ``passing $a$ through $b$'', leaves every amplitude unchanged. One can show that $a$ and $b$ braid trivially if and only if their Hopf link factorizes $S_{ab} = d_a d_b$~\cite{muger2003structure}. The set of transparent lines of a preMTC $\cC$, denoted by $\cZ_2(\cC)$, is called the M\"uger center and is closed under fusion~\cite{muger2003structure, drinfeld2010braided}.

One defines a preMTC to be \emph{modular} (and hence an MTC) if its M\"uger center is trivial, that is, if there are no non-trivial transparent lines\footnote{Another common, and equivalent, definition is that the $S$ matrix is invertible~\cite{drinfeld2010braided}.}. A general statement, which we will refer to as the \emph{Modularity Principle}, is that in a TQFT the 1-form symmetries satisfy modularity. Since in a gapped topological phase, the 1-form symmetries of the IR TQFT correspond to anyons, this gives rise to the ``remote detectability principle'' for gapped topological phases: any non-trivial anyon can be ``detected'' by its braiding with some other anyon~\cite{Kitaev_2006, kong2014braidedfusioncategoriesgravitational}.

To illustrate these ideas, let us contrast the gapless $\mathbb{Z}_2$ spin liquid introduced above with a gapped topological phase such as the toric code (which one can obtain from the gapless $\mathbb{Z}_2$ spin liquid by gapping out the fermion). The IR TQFT of the latter has two independent invertible topological lines, which we label $e$ and $m$, together with their composite $f$. Every non-trivial line is detected by some other line: $S_{em} = S_{ef} = S_{mf} = -1$, and thus modularity is satisfied. 

By contrast, in the gapless $\mathbb{Z}_2$ spin liquid, the $e$ and $m$ lines cease to be topological in the IR QFT. To see this, consider the spatial picture, where deforming an $e$ or $m$ line operator generates a $-1$ phase factor whenever it crosses a fermion, these now being present in the IR. The $f$ line, on the other hand, remains topological in the IR. (Indeed, in the field theory~\eqref{eq:field_theory_gapless_spin_liquid}, $m$ is the Wilson line of $B$, which around a closed curve measures the fermion parity of the enclosed region, while $f$ is the Wilson line of $A$, which is topological by flatness of $A$.) But since $S_{ff} = 1$ (and there are no other topological lines to braid with), $f$ is transparent. Hence, modularity is not satisfied, and the 1-form symmetries are described by a preMTC rather than an MTC. 

\secheading{Endability and the Endpoint Completeness Principle}\label{sec:endability}

Another important property of topological lines is endability. We say that a topological line $a$ in a QFT is \emph{endable} if there exists a (generally non-topological) line defect \emph{with endpoints} that coincides with $a$ everywhere away from its endpoints. Similarly, in the spatial picture, this means that the symmetry operator can be ``cut open'' so that it acts on a curve with endpoints. The terminated operator does not commute with local operators located near the endpoints, so we can view it as creating a fractionalized excitation at each endpoint.

To illustrate endability, consider again the gapless $\mathbb{Z}_2$ spin liquid. Before gauging fermion parity, there is a local (fermionic) operator $\psi^\dagger$ that inserts a fermion at a particular position. After gauging, $\psi^\dagger$ no longer exists as a local operator (as it is not gauge invariant), but it survives as the termination of the topological line $f$, the Wilson line of the $\mathbb{Z}_2$ gauge field: the line $f$ is endable~\cite{Kitaev_2006}. The fermion is a fractionalized excitation since it can only be created at the endpoints of $f$; this explains why it can have fermionic statistics despite emerging in a purely bosonic model. 

There is an important physical interpretation of endable topological lines in a scale-invariant IR QFT: they correspond to \emph{gapless} fractionalized excitations. To see this, note that by applying the dilatation operator of the QFT, we can make the energy cost of the endpoint excitations arbitrarily small. We emphasize that the (local) operator obtained by cutting open a closed line must be an operator of the IR QFT itself: a line that can only be cut open in the microscopic theory, at a finite energy cost (like the anyons of a gapped phase) is not endable in this sense.

\begin{figure}[t]
\centering
\begin{tikzpicture}[x=1cm,y=1cm,lab/.style={font=\footnotesize,inner sep=1pt}]
  \node at (-0.7,0) {$\dfrac{S_{ab}}{d_a}$};
  \draw[aline,marr=0.6] (0,-1) -- (0,1);
  \node[enddot] at (0,-1) {}; \node[enddot] at (0,1) {};
  \node[lab,lineA] at (0.2,-0.7) {$a$};
  \node at (0.75,0) {$=$};
  \node[lab] at (0.75,0.32) {(i)};
  \begin{scope}[shift={(1.85,0)}]
    \draw[bline] (0.5,0) arc[start angle=0,end angle=180,x radius=0.5,y radius=0.19];
    \draw[gap] (0,0.02) -- (0,0.4);
    \draw[aline,marr=0.85] (0,-1) -- (0,1);
    \node[enddot] at (0,-1) {}; \node[enddot] at (0,1) {};
    \draw[gap] (250:0.5 and 0.19) arc[start angle=250,end angle=290,x radius=0.5,y radius=0.19];
    \draw[bline,marr=0.8] (-0.5,0) arc[start angle=180,end angle=360,x radius=0.5,y radius=0.19];
    \node[lab,lineA] at (0.2,-0.7) {$a$};
    \node[lab,lineB] at (0.68,-0.2) {$b$};
    \draw[-{Stealth[length=3pt]},gray,densely dashed,line width=0.5pt] (0.72,0.1) -- (0.72,1.15);
  \end{scope}
  \node at (3.05,0) {$=$};
  \node[lab] at (3.05,0.32) {(ii)};
  \begin{scope}[shift={(4.05,0)}]
    \draw[aline,marr=0.6] (0,-1) -- (0,1);
    \node[enddot] at (0,-1) {}; \node[enddot] at (0,1) {};
    \draw[bline] (0.5,1.4) arc[start angle=0,end angle=180,x radius=0.5,y radius=0.19];
    \draw[bline,marr=0.8] (-0.5,1.4) arc[start angle=180,end angle=360,x radius=0.5,y radius=0.19];
    \node[lab,lineA] at (0.2,-0.7) {$a$};
    \node[lab,lineB] at (0.68,1.2) {$b$};
  \end{scope}
  \node at (5.2,0) {$=$};
  \node[lab] at (5.2,0.32) {(iii)};
  \node at (5.75,0) {$d_b$};
  \draw[aline,marr=0.6] (6.3,-1) -- (6.3,1);
  \node[enddot] at (6.3,-1) {}; \node[enddot] at (6.3,1) {};
  \node[lab,lineA] at (6.5,-0.7) {$a$};
\end{tikzpicture}
\caption{Every endable line is transparent. A loop of an arbitrary topological line $b$ encircles an open $a$ line. (i) Away from its endpoints, the open line is indistinguishable from the topological line $a$, so the loop can be removed at the cost of a factor $S_{ab}/d_a$, according to Fig.~\ref{fig:S_matrix}(c). (ii) Alternatively, the loop $b$ can be slid along the $a$ line and past its endpoint without ever touching it, and (iii) shrunk to a point.}
\label{fig:endable_transparent}
\end{figure}
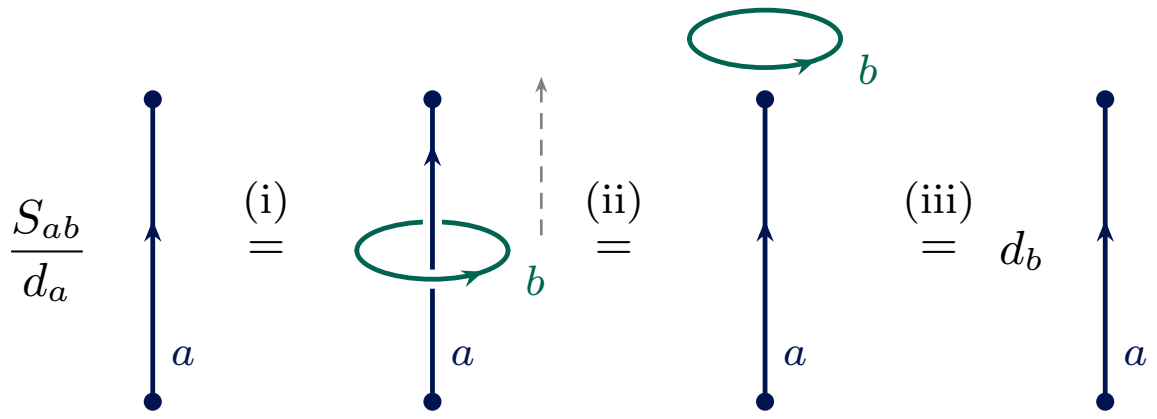

Now we can ask whether it is possible to tell from the data of a preMTC which topological lines are endable. Firstly, we observe that any endable line must be transparent, as demonstrated graphically in Fig.~\ref{fig:endable_transparent}~\cite{Rudelius_2020}. Indeed, if $a$ is an endable line and $b$ is a topological line encircling some open line $a$, we can either remove the loop at the cost of a factor $S_{ab}/d_a$, according to Fig.~\ref{fig:S_matrix}(c), or slide the $b$ loop along the $a$ line and past its endpoint without ever crossing $a$, and then shrink the loop to a point at the cost of a factor $d_b$. Then, $S_{ab} = d_a d_b$ for all $b$, and $a$ must be transparent. From this, it also follows that gapless fractionalized excitations can only be bosons or fermions.

The above argument only shows that a transparent line \emph{could} be endable. \emph{A priori} one might expect that it is impossible to say more, since the preMTC describes the topological data of topological lines (which one could refer to as a ``kinematic'' property of the QFT), while the cut-open defects are not topological, and thus their existence or non-existence could be viewed as a ``dynamical'' property of the QFT. Nevertheless, here we want to argue that every line that braiding allows to end does end. We will refer to this statement as the \emph{Endpoint Completeness Principle}: 
\principle{Endpoint Completeness Principle}
{In any consistent (2+1)-D QFT, a topological line is endable if and only if it is transparent.}
In particular, applied to the IR QFT that describes a gapless topological phase, this means that all transparent topological lines describe gapless fractionalized excitations (this was previously proposed for the special case of anyon condensation transitions in Ref.~\cite{EckChen2026:critical_excitations}). 

It is easy to see that the regular Modularity Principle for gapped topological phases is a corollary of this statement. Specifically, an equivalent formulation of the regular Modularity Principle (the contrapositive of the formulation described in Sec.~\ref{sec:modularity}) is that if the IR 1-form symmetries fail to be modular, then the system must be gapless. The Endpoint Completeness Principle can be regarded as giving a more granular picture of the mechanism by which the system becomes gapless: the transparent lines become endable and give rise to gapless fractionalized excitations.

The Endpoint Completeness Principle is likely to be a special case of some more general ``completeness principle'' for QFTs; we discuss the general statement in Appendix~\ref{app:symtft}. Before giving our argument for the Endpoint Completeness Principle, let us discuss an analogous statement for 0-form symmetries. Consider a QFT in $d$ spatial dimensions with a finite Abelian 0-form symmetry $G$. One can ask whether a ``modularity'' condition is satisfied for the 0-form symmetry. In particular, the symmetry that could potentially ``braid'' with it would be a $d$-form symmetry. The scenario where this occurs would be if the $G$ symmetry is spontaneously broken. In this case there is an IR emergent $\widehat{G} = \mathrm{Hom}(G, \mathrm{U}(1))$ $d$-form symmetry corresponding to the label for the different symmetry-breaking vacua. The fact that the vacua get exchanged by the $G$ 0-form symmetry reflects the non-trivial ``braiding'' between the $G$ 0-form symmetry and the $\widehat{G}$ $d$-form symmetry.

Thus, if any non-trivial elements of $G$ are ``transparent'', it means that the $G$ symmetry is not fully spontaneously broken, but at most broken down to some subgroup $H \leq G$ (this should apply to finite non-Abelian 0-form symmetries as well). The analogous statement to the Endpoint Completeness Principle is therefore that if a 0-form symmetry is \emph{not} spontaneously broken, then it is endable in the IR QFT. Indeed, in (1+1)-D, the statement can be shown directly from modular invariance: in a unitary, compact CFT with a unique vacuum, every 0-form symmetry is endable~\cite{chang2019topological}.

The endability condition for a 0-form symmetry has also been referred to as ``splittability'' and has received considerable attention in the QFT literature~\cite{harlow2019constraints, harlow2021symmetries, benedetti2022generalized}, in part due to its relation via AdS/CFT correspondence to the conjecture that quantum gravity should not admit any global symmetries. In the algebraic QFT framework, splittability can be shown to be true in a QFT that satisfies the ``split condition'', which is believed to hold in sufficiently reasonable QFTs~\cite{harlow2021symmetries, buchholz1986noether}.

In any case, returning to the Endpoint Completeness Principle in (2+1)-D, we can give a convincing argument as follows. Consider a QFT $\cT$ whose topological line operators form the preMTC $\cC$. The transparent lines form the M\"uger center $\cZ_2(\cC)$, and due to a theorem by Deligne~\cite{deligne2002categories, drinfeld2010braided}, we have
\begin{equation}
    \cZ_2(\cC)\simeq \Rep(G,z),
\end{equation}
where $G$ is a finite group and $z \in G$ is a central element with $z^2=1$. Transparent lines are thus labeled by irreducible representations $\pi$ of $G$, and are either bosonic or fermionic, with topological spin
\begin{equation}
    \theta(\pi)= \pi(z) = \pm 1. 
\end{equation}

Consider first the bosonic case $z=1$, for which $\cZ_2(\cC) \simeq \Rep(G)$. In this case, we can gauge the $\mathrm{Rep}(G)$ symmetry, giving a QFT $\cT'$ with a $G$ 0-form symmetry. The process is reversible; gauging $G$ will take us back to the original QFT $\cT$~\cite{drinfeld2010braided}.

First of all, we observe that the $G$ symmetry in $\mathcal{T}'$ cannot be spontaneously broken. If it were spontaneously broken down to a subgroup $H$, then the gauge field would be ``Higgsed'', or more precisely, the symmetry action on the QFT would factor through the functor $\mathrm{Rep}(G) \to \mathrm{Rep}(H)$, which should be viewed as a ``non-faithful action'' if $H \neq G$, contrary to our assumption. Consequently, local operators in $\mathcal{T}'$ carry representations of $G$. Upon gauging $G$ to get back to $\mathcal{T}$, these operators become terminations of the $\mathrm{Rep}(G)$ 1-form symmetry, implying endability of the corresponding transparent lines.

We still need to consider the possibility of ``missing charges'', i.e.\ there could be representations of $G$ not carried by any local operator in $\mathcal{T}'$. This is equivalent to the statement that there is a non-trivial normal subgroup $N \trianglelefteq G$ that acts trivially on all local operators~\cite{Rudelius_2020}. If there are no missing charges, then the Endpoint Completeness Principle follows.

In order to show that $N=1$, suppose to the contrary that $N \neq 1$. Then, certain gauge charges are absent from $\cT$, and the resulting gauge theory $\cT'$ has (possibly non-invertible) 1-form symmetries for each $G$-conjugacy class in $N$, reflecting the missing gauge charges~\cite{Rudelius_2020}.
Now, a flux line $\ell_n$ corresponding to the $G$-conjugacy class $[n]$ braids with the Wilson line $r\in\Rep(G)$ as follows
\begin{equation}
    \frac{S_{\ell_n r}}{d_{\ell_n} d_r}=\frac{\chi_r(n)}{\chi_r(1)},
\end{equation}
where $\chi_r$ is the character of the representation $r$, which is non-trivial for at least one $r \in \Rep(G)$ if $[n]$ is non-trivial. Thus, for non-trivial $n \in N$, $\cT$ has a topological line $\ell_n$ braiding non-trivially with $\Rep(G)$, contradicting its transparency. Hence, $N =1$, which completes our proof of the Endpoint Completeness Principle in the bosonic case, $z=1$.

For $z \neq 1$, the proof proceeds similarly; in this case, one can obtain our original QFT $\mathcal{T}$ by starting from a \emph{fermionic} system $\mathcal{T}'$ with fermionic symmetry $G$ (with $z$ acting as fermion parity) and then gauging $G$~\cite{Gaiotto_2016}. Then similar arguments will apply as before. This completes our proof of the Endpoint Completeness Principle.

Finally, let us remark that the argument for the Endpoint Completeness Principle easily generalizes to topological lines of QFTs in any space-time dimension $D \geq 3$. The $D=3$ case was considered above. For $D > 3$, the topological lines are expected to be described by a symmetric fusion category $\mathcal{C}$, i.e. \ all lines of $\cC$ braid trivially with one another. In particular, one can consider the subcategory $\cC_{\mathrm{tran}} \leq \cC$ of topological lines that have trivial braiding with all codimension-2 topological operators in spacetime, which is itself a symmetric fusion category. Repeating the above argument, we find that a topological line is endable if and only if it is in $\cC_{\mathrm{tran}}$, because a non-endable topological line would imply the existence of ``magnetic'' codimension-2 topological operators  with non-trivial braiding with the line. Thus, the transparent topological lines correspond to gapless point-like fractionalized excitations in any spatial dimension $\geq 2$.

Of course, in higher dimensions we can also ask about gapless fractionalized excitations of spatial dimension $k > 0$. We leave this for future work.

\section{General structure of fractionalized excitations} \label{sec:fractional_excitations}

So far, we have given a general characterization of the \emph{gapless} fractionalized excitations; they correspond to endpoints of transparent (and therefore endable) 1-form symmetries. We will henceforth refer to these as ``type-I'' excitations. In this section we develop a more general theory that incorporates both gapped \emph{and} gapless fractionalized excitations.

Gapped excitations are, by definition, \emph{not} in the spectrum of the IR QFT. However, in the fully gapped case, for example, where the IR is described by a TQFT, one would instead view gapped excitations as \emph{defects}. We will adopt a similar viewpoint to describe gapped excitations in a general QFT. 

\subsection{The classification}

Suppose, therefore, that we have a point-like defect in 2-dimensional space. We can view it as the ground state of a defect Hamiltonian. Away from the defect, the Hamiltonian of the system is unchanged relative to the defect-free Hamiltonian, so it is governed by the same IR QFT and we have the same 1-form symmetries as before. However, a topological line $a$ encircling the defect can have a non-trivial eigenvalue $\lambda_a \in \CC$, in which case we say that the defect is \emph{detected} by (or charged under) the 1-form symmetry. This contrasts with the case where the defect is absent, where the topological deformation property ensures a trivial eigenvalue $\lambda_a = d_a$. Note that, because the topological deformation property holds in every state of the IR QFT, a defect detected by the 1-form symmetry is always gapped (with respect to the original Hamiltonian).

For simplicity, let us first consider the case where all 1-form symmetries are invertible and therefore form a finite Abelian group $A$. Taking into account the fusion rules for the 1-form symmetries, the possible 1-form symmetry charges carried by the defects are then classified by the dual group $\widehat A = {\rm Hom} (A, {\rm U}(1))$. 

More generally, we have to use the fusion rules of the preMTC, 
\begin{equation}
    a \times b = \sum_{c} N_{ab}^c c. 
\end{equation}
Then, the eigenvalues of the topological lines encircling the defect must satisfy 
\begin{equation}\label{eq:fusion_character}
    \lambda_a \lambda_b = \sum_c N_{ab}^c \lambda_c,
\end{equation}
together with $\lambda_1 = 1$. A set of $\lambda_a$'s satisfying these properties is known as a \emph{fusion character} of the preMTC $\cC$~\cite{Kitaev_2006}, and we denote the set of fusion characters by $\widehat \cC$. One can show that if $\cC$ has $n$ simple objects, then there are exactly $n$ distinct fusion characters in $\widehat \cC$ (see Appendix~\ref{app:fusion_characters}). 

Crucially, there are two different kinds of gapped fractionalized excitations. To see this, note that the $S$-matrix defines a map from the 1-form symmetries to the fusion characters, 
\begin{equation}\label{eq:type_II}
    \varphi: \cC \to \widehat \cC, \qquad \varphi(a)_b  = \frac{S_{ab}}{d_a}
\end{equation}
where $\varphi(a)_b$ is the eigenvalue of a $b$-loop encircling the line $a$, as in Fig.~\ref{fig:S_matrix}(c), and thus satisfies Eq.~\eqref{eq:fusion_character}. For MTCs $\varphi$ is a bijection (since $S$ is invertible), and all fusion characters are of this form,  but for preMTCs this is no longer the case. 

We will label a gapped fractionalized excitation as ``type-II'' if its corresponding non-trivial fusion character is in the image of $\varphi$, that is, if it is of the form $\varphi(a)$ for some 1-form symmetry $a$, and ``type-III'' otherwise. In other words, type-II excitations can be created at the endpoint of a topological line operator, whereas type-III excitations cannot. Therefore, a type-II excitation can be moved from $x$ to $y$ without disturbing the system along the way, since the topological line operator that transports it commutes with the Hamiltonian except at its endpoints, while for type-III excitations this is not the case. 

To illustrate the classification, consider again the invertible case, where the 1-form symmetries form an Abelian group $A$ and the fusion characters are labeled by elements of $\widehat A$. The map induced by the $S$-matrix  $\varphi : A \to \widehat A$ is a group homomorphism, and, type-I excitations correspond to $\ker \varphi$, type-II excitations to $\im \varphi $, and type-III excitations to $\widehat{A} \setminus \im \varphi$. Note that this data fits into the exact sequence
\begin{equation}\label{eq:Abelian_sequence}
    0 \to \ker\varphi \to A \xrightarrow{\,\varphi\,} \widehat A \to \coker\varphi \to 0,
\end{equation}
where $\coker\varphi = \widehat A/\im\varphi$. The pairing $\ker \varphi \times \coker\varphi\to {\rm U}(1)$ induces the isomorphism $\coker \varphi \simeq \widehat{\ker\varphi}$, which corresponds to restricting a fusion character over $A$ to obtain a fusion character over the M\"uger center, $\ker \varphi$. Therefore, type-III excitations are those that sit in a non-trivial class in $\coker \varphi$ and are thus detected by the 1-form symmetries corresponding to type-I excitations. 

For a general preMTC, this structure extends as follows. Restricting a fusion character over $\cC$ to its M\"uger center yields a character over $\cZ_2(\cC) = \Rep(G,z)$. One can then show that a defect defines a type-II excitation if and only if this restricted character is trivial, and construct a sequence analogous to Eq.~\eqref{eq:Abelian_sequence} (see Appendix~\ref{app:fusion_characters} for details). Therefore, type-III excitations are precisely those \emph{detected by} the endable topological lines, while type-II excitations are invisible to them. In particular, type-III excitations exist if and only if type-I excitations do (assuming that all fusion characters are carried by some defect, as argued in Sec.~\ref{sec:generalized_modularity_principle}).

The fractionalized excitations in gapless phases thus satisfy a \emph{generalized modularity principle}: every type-II excitation braids non-trivially with another, while every non-trivial type-I excitation detects some type-III excitation. In gapped phases, only type-II excitations exist, and we recover the regular Modularity Principle.

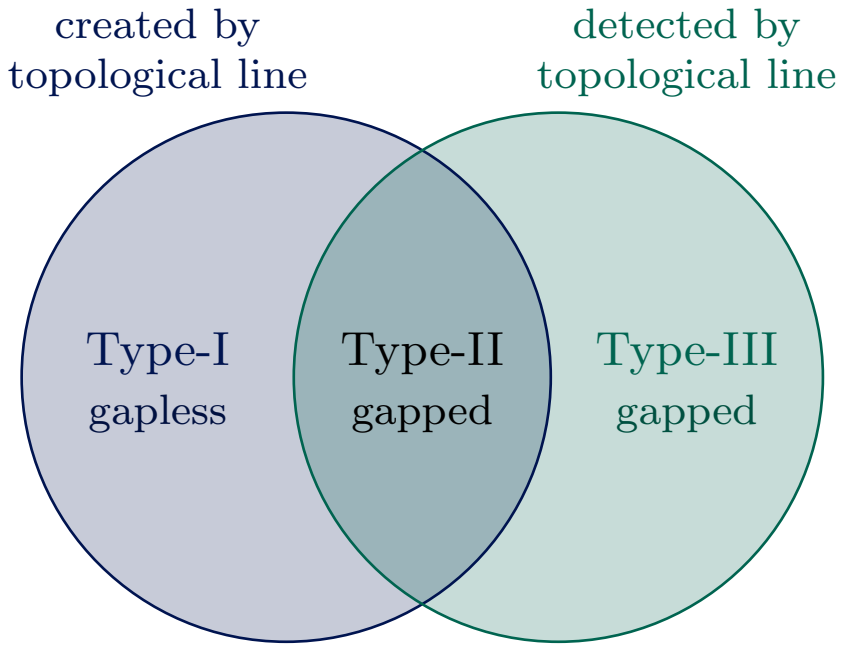
\begin{figure}[t]
\centering
\definecolor{typeI}{RGB}{0,20,80}
\definecolor{typeIII}{RGB}{0,100,80}
\begin{tikzpicture}[x=1cm,y=1cm, lobe/.style   = {font=\small}, caplab/.style = {font=\footnotesize,align=center,inner sep=1pt}]

  \def\Rad{1.75}   
  \def\Off{0.9}   
   \def\textplacing{1.75}   
  \fill[typeI,  fill opacity=0.22] (-\Off,0) circle (\Rad);
  \fill[typeIII,fill opacity=0.22] ( \Off,0) circle (\Rad);

  \draw[typeI,  line width=0.5pt] (-\Off,0) circle (\Rad);
  \draw[typeIII,line width=0.5pt] ( \Off,0) circle (\Rad);

  \node[caplab,typeI]   at (-\textplacing, 2.15 ) {created by\\topological line};
  \node[caplab,typeIII] at ( \textplacing, 2.15) {detected by\\topological line};
  
  \node[lobe,typeI]   at (-\textplacing, 0.16) {Type-I};
  \node[lobe]         at ( 0.00, 0.16) {Type-II};
  \node[lobe,typeIII] at ( \textplacing, 0.16) {Type-III};

  \node[font=\footnotesize,typeI!80!black]   at (-\textplacing,-0.24) {gapless};
  \node[font=\footnotesize]         at ( 0.00,-0.24) {gapped};
  \node[font=\footnotesize,typeIII!80!black] at ( \textplacing,-0.24) {gapped};
\end{tikzpicture}
\caption{Fractionalized excitations can be created and/or detected by topological symmetry lines. By the Endpoint Completeness Principle, a symmetry line is endable if and only if it is transparent to all symmetry lines, and thus type-I excitations are gapless, while type-II and type-III excitations are gapped. In gapped phases, the two circles sit on top of each other, and therefore all excitations are type-II.}
\label{fig:topological_excitation_types}
\end{figure}

We can summarize the classification of fractionalized excitations in gapless systems as follows:

\begin{itemize}\itemsep2pt
    \item \emph{Type-I} excitations are created at the endpoints of transparent topological lines, and therefore cannot be detected by 1-form symmetries. By the Endpoint Completeness Principle, they are gapless.
    \item \emph{Type-II} excitations are created at the endpoints of non-transparent topological lines. They are necessarily gapped. In gapped phases, all fractionalized excitations are of this type.
    \item \emph{Type-III} excitations are created at the endpoints of non-topological lines, but can still be detected by topological lines. They are also gapped.
\end{itemize}
This can also be nicely depicted by a Venn diagram, as shown in Fig.~\ref{fig:topological_excitation_types}.

Let us remark that, if the IR QFT is a conformal field theory (CFT), then, in addition to viewing these defects as gapped excitations, we can view them as conformal defects of the CFT~\cite{Billo2016:defects_CFT}. To see this, consider a defect of the CFT that is invariant under the residual space-time translation and rotation symmetry, and is detected by the 1-form symmetry, that is, it has a non-trivial fusion character. Now, run a renormalization group (RG) flow on the defect~\cite{Cuomo2022:RG_flows_line_defects}; it should eventually flow towards an IR conformal defect fixed point. Because the defect is charged under the 1-form symmetries, the IR fixed point cannot be trivial or decoupled from the CFT; hence the only possibility is that it corresponds to a non-trivial conformal defect. In this language, type-II corresponds to a defect which is also topological, while type-III corresponds to a merely conformal defect, which nevertheless has non-trivial braiding with topological defects.

\subsection{Examples}\label{sec:fractional_excitations_examples}

Let us illustrate this classification with simple examples. Consider first the gapless $\mathbb Z_2$ spin liquid. Its only non-trivial topological line is transparent and can end on the gapless fermion, which is therefore a type-I excitation. On the other hand, the flux/vison corresponds to a type-III excitation (this particular system does not have any type-II excitations).

Next, consider the $e$-proliferation transition from the (2+1)-D $\mathbb{Z}_2$ toric-code phase to the Higgs phase. The critical theory is Ising$^*$, the three-dimensional Ising CFT with its $\mathbb{Z}_2$ symmetry gauged. At criticality, the $e$ line is transparent and can end on the critical Ising field, making the electric charge a type-I excitation, while the flux $m$ remains gapped and is type-III, defining the conformal Ising twist defect~\cite{Billo2013:defectsIsing, Gaiotto2014:twist_defect}. 

More generally, consider a proliferation transition~\cite{cheng2026:proliferation_transition, ChengSeiberg2026:peeling, Cheng2026:nonAbelian_proliferation, SchaferNameki2026:proliferation, GaiSchaferNameki2026:quantum_doubles, EckChen2026:critical_excitations, Ji2026:selfdual_higgs, Cordova2025:higgsing} out of a gapped phase with MTC $\cM$, at which the anyons in a fusion subcategory $\cE \subset \cM$ become gapless. Assuming no new emergent lines at criticality, the lines that remain topological at criticality are those that braid trivially with $\cE$, which form its centralizer $\cE'$ in $\cM$: the 1-form symmetry of the critical theory is $\cC = \cE'$. The transparent 1-form symmetries are therefore 
\begin{equation}\label{eq:proliferation_transition}
    \cZ_2(\cC) = \cC \cap \cC' = \cC \cap \cE   
\end{equation}
since $\cE'' = \cE$ in an MTC~\cite{muger2003structure}. Hence, while all fractionalized excitations are type-II in the gapped phase, at the critical point the endpoint of the lines in Eq.~\eqref{eq:proliferation_transition} become type-I excitations, whereas the anyons that braid non-trivially with them cease to be topological and instead become type-III excitations. Note that if $\cE$ is not symmetric (namely $\cE \cap \cE' \neq \cE$), the gap of anyons  in $\cE$ that are not in $\cE'$ also goes to zero as we approach the transition, but they are not created nor detected by topological lines, and therefore are not fractionalized excitations according to our classification.

Conversely, every preMTC $\cC$ can in principle be realized at a proliferation transition. Indeed, taking, for instance, $\cM = \cZ_1(\cC)$, the Drinfeld center of $\cC$, which is an MTC that contains $\cC$~\cite{muger2003structure, drinfeld2010braided}, and proliferating $\cE = \cC'$, the 1-form symmetry at criticality is precisely $\cE' = \cC'' = \cC$  (again, assuming no new emergent lines at criticality). We will revisit this argument when we discuss the Mixed State Endpoint Completeness Principle in Sec.~\ref{sec:relation_mixed_state}.

\subsection{Completeness of the defect spectrum} \label{sec:generalized_modularity_principle}

One can now ask whether every fusion character is actually carried by some defect of the QFT. We argue that the answer is yes whenever the 1-form symmetry is \emph{faithful}, that is, whenever every non-trivial topological line detects some defect, and a closure property of the defects, as discussed below. 

Consider first the invertible case, with 1-form symmetry $A$ and fusion characters $\widehat A$. Crucially, two defects with charges $\lambda, \lambda' \in \widehat A$ can be ``fused'' into a single defect of charge $\lambda \star\lambda' \in \widehat A$, defined as $ (\lambda \star\lambda')_a = \lambda_a\lambda_a'$, since an invertible $a$-loop encircling both defects can be reduced to the product of two $a$-loops, one around each defect. Therefore, since the trivial defect is always present, the set of realized characters forms a subgroup $\cD \leq \widehat A$. But any proper subgroup of $\widehat A$ is invisible to some non-trivial line in $A$, so faithfulness requires $\cD = \widehat A$: every charge is carried by some defect\footnote{Note that a subset $\cD \subset \widehat A$ which is not a subgroup of $\widehat A$ can be detected by every non-trivial 1-form symmetry in $A$ without satisfying $\cD = \widehat A$.}.

The general case is treated in Appendix~\ref{app:fusion_characters}. The underlying idea is the same: faithfulness, together with a suitable notion of closure of defects under ``fusion'', forces every fusion character to be realized. However, at the moment we have not established that the mathematical fusion rule we define for defects is the physically correct one. We also remark that the fusion rule does \emph{not} necessarily derive from a fusion category as it would for anyons in a gapped topological phase. A full understanding of this structure is beyond the scope of this work. 

\subsection{Braiding of fractionalized excitations}

An important property which fractionalized excitations in gapped topological phases can have is non-trivial braiding statistics—indeed, this is the source of the term ``anyon''.

In gapless topological phases, type-I and type-II excitations at least have an abstract mathematical notion of ``braiding'' coming from the underlying preMTC. However, there is still the question of how to access this braiding operationally. In particular, one can imagine using an external probe (i.e.\ a modification of the Hamiltonian near some number of points) to trap excitations at particular locations and move them around. This only works for type-II and type-III excitations, because type-I excitations are free to move around even under the dynamics of the unmodified Hamiltonian, so they cannot be trapped. Also note that in gapless systems it does not make sense to consider ``adiabatic'' braiding. However, so long as the braiding occurs at a rate small compared to the energy scale at which the 1-form symmetries cease to be good symmetries (in other words, the gap to type-II/III excitations, which is still nonzero even though the system is gapless), the defect class of the trapped excitations (defined by its fusion character) should remain fixed as they are moved.

In this regime, we expect that one should be able to access the topological braiding statistics of the type-II excitations in a topologically protected way. However, we leave a detailed derivation for future work. It will also be interesting to determine whether type-III excitations can have well-defined braiding statistics of their own, or if not, what generally happens when they are moved around each other.

\section{Symmetry fractionalization in gapless topological phases} \label{sec:symmetry_fractionalization}

A consequence of the fact that the excitations in topological phases are fractionalized is \emph{symmetry fractionalization}: excitations can carry fractional charges or projective representations of a microscopic 0-form symmetry. Familiar examples in gapped systems include the $\nu = 1/3$ fractional quantum Hall effect, where Laughlin quasi-particles carry charge $1/3$ under $\mathrm{U}(1)$ symmetry~\cite{Laughlin}, and a spin liquid, where spinons can carry half-integer representations of $\mathrm{SO}(3)$ spin rotation symmetry~\cite{Symmetry_Fractionalization_Essin_Hermele}. In this section, we develop the general theory of symmetry fractionalization in gapless phases.

The main point is that in a gapless phase there are two distinct mechanisms whereby fractionalized excitations can carry fractional charges under a microscopic 0-form symmetry. Physically, either the endpoints of topological lines (type-I and type-II) or the defects (type-II and type-III) can carry projective representations. Note that since endpoints of non-transparent topological lines define type-II defects, these two mechanisms are \emph{not} completely independent and, in fact, in gapped phases they coincide.

Before discussing these two mechanisms in generality, let us illustrate them in a gapless $\ZZ_2$ spin liquid enriched by a microscopic spin-rotation symmetry $G = \mathrm{SO}(3)$. First, we can construct a model where the fermion (type-I) carries half-integer spin by starting from a system in which the fermion transforms under the fundamental representation of a spin rotation symmetry $\widetilde G = \mathrm{SU}(2)$, and gauging the $\ZZ_2$ fermion parity. The corresponding invariant, valued in $\mathcal{H}^2(G, \mathbb{Z}_2)$, is precisely the \emph{projective symmetry group} (PSG) classification for the case of the gapless $\mathbb{Z}_2$ spin liquid~\cite{PSG_XG_Wen}. On the other hand, the PSG classification is incomplete because it does not take into account the possibility of fractional charges/projective representations carried by the gapped vison excitation (type-III)~\cite{Symmetry_Fractionalization_Essin_Hermele}. For instance, the vison could carry half-integer spin under the microscopic $G = \mathrm{SO}(3)$ symmetry~\cite{Yao_1010}. In Appendix~\ref{app:vison_projective_rep_SO3}, we describe a model in which this occurs, while the gapless fermion is spinless.

Let us now turn to the general theory. It can be derived from the formal classification of “symmetry enriched gapless topological order” from Symmetry Topological Field Theory (SymTFT) discussed in recent works~\cite{Bhardwaj_2026_gapless_phases, wen2025topologicalholography21dgapped}, as we show in Appendix~\ref{app:symmetry_fractionalization}. However, in the main text we will focus on a more concrete physical picture in terms of the fractionalized excitations. We assume that the 0-form symmetry $G$ is not spontaneously broken.

We start by introducing the notion of a hypergroup~\cite{Burnside_type_results_Burciu_Palcoux}, which will allow us to treat the three types of fractional excitations on the same footing, and then describe how a symmetry can define a projective action on it. We will then apply this to endpoints of topological lines and defects, and discuss the constraint that relates these two.

\subsection{Projective actions and hypergroups}\label{sec:symmetry_fractionalization_hypergroup}

Given a finite set $X$ (e.g.\ the set of simple topological lines of a preMTC $\cC$, or the set $\widehat \cC$ of its fusion characters), we can endow it with the structure of a hypergroup by specifying an associative, commutative product
\begin{equation}
    x \star y = \sum_{z} p_{xy}^z z, \quad p_{xy}^z \geq 0, \quad \sum_z p_{xy}^z = 1
\end{equation}
with a unit $1 \in X$ and an involution $x \mapsto \bar x$, such that $p^1_{xy} > 0 $ iff $y = \bar x$~\cite{Burnside_type_results_Burciu_Palcoux}. In other words, a hypergroup generalizes the notion of a finite Abelian group by allowing the product of two elements to be a probability distribution over $X$. For instance, in a preMTC the topological lines define a hypergroup $\cC$, with $\star$ given by the fusion rules and coefficients $p_{ab}^c = \frac{d_c}{d_ad_b}N_{ab}^c$. 

A character of $X$ is a map $\chi: X\to\mathbb C$ with $\chi(1)=1$ and
\begin{equation}
    \chi(x)\chi(y)=\sum_z p_{xy}^{z}\chi(z). 
\end{equation}
For example, if $X = \cC$ the characters are precisely the normalized fusion characters $\lambda_a/d_a$ of Sec.~\ref{sec:fractional_excitations}. Under the pointwise product $(\chi \star \xi)(a) = \chi(a) \xi(a)$ the characters themselves form a hypergroup $\widehat X$, the \emph{dual} of $X$\footnote{For a general hypergroup the coefficients $p_{\chi \xi}^\eta$ of the ``dual hypergroup'' could be negative (in which case the dual is not strictly a hypergroup). For the hypergroups associated with a preMTC this does not happen, see Appendix~\ref{app:fusion_characters}.}, as described in Appendix~\ref{app:fusion_characters}, with $\widehat{\widehat X} = X$.

Lastly, we say that an element $x$ of the hypergroup $X$ is \emph{invertible} if $x \star \bar x = 1$. Then, an element of the dual hypergroup $\chi : X \to \CC$ is invertible if and only if $|\chi(x)|=1$ for every $x \in X$, or equivalently, if $\chi(x)\chi(y)= \chi(z)$ whenever $p_{xy}^z > 0$, see Appendix~\ref{app:fusion_characters}. It follows that the set of invertible elements and the set of invertible characters form Abelian groups $\Inv(X)$ under $\star$, and $\Inv(\widehat X)$ under pointwise multiplication. In our case, $\Inv(\cC)$ is the group of Abelian lines, i.e.\ those with $d_a = 1$, and $\Inv(\widehat{ \cC})$ is the group of fusion characters for which $\lambda_a/d_a$ is a phase for every line $a$.  

Now suppose a symmetry group $G$ acts projectively on excitations whose fusion structure is described by a hypergroup $X$. That is, $G$ acts on an excitation $x \in X$ by a unitary $U_x(g)$, such that 
\begin{equation}\label{eq:projective_representation_general}
    U_x(g) U_x(h) = \omega_x(g, h) U_x(gh) ,   
\end{equation}
where $\omega_x(g, h)$ is a phase factor and associativity makes $\omega_x$ a 2-cocycle. We require this to be consistent with the fusion structure of the hypergroup, 
\begin{equation}
    p_{xy}^z > 0 \quad \Longrightarrow \quad  \omega_x(g, h) \omega_y(g, h) = \omega_z(g, h).
\end{equation}
In other words, for each $g$ and $h$, $\omega_\bullet(g, h)$ defines an invertible character of $X$. Moreover, there is a freedom to multiply the unitaries by phase factors, $U_x(g) \to \gamma_x(g) U_x(g)$, as long as they are consistent with fusion, $\gamma_\bullet(g) \in \Inv(\widehat X)$, which shifts $\omega_x(g,h)$ by the coboundary of $\gamma$. Therefore, the symmetry fractionalization of the excitations labeled by $X$ is classified by a class 
\begin{equation}\label{eq:fractionalization_hypergroup}
    \omega \in \cH^2(G, \mathrm{Inv}(\widehat{X})).
\end{equation}
Once the fractionalization class is fixed, it determines the projective representation of $G$ carried by the excitation corresponding to $x \in X$. Indeed, the canonical pairing $X \times \mathrm{Inv}(\widehat{X})  \to {\rm U}(1)$ induces a map
\begin{equation}
    \cH^2(G, \mathrm{Inv}(\widehat{X}))  \times X \to \cH^2(G, {\rm U}(1)).
\end{equation}
Note, however, that there can also be non-trivial fractionalization data that maps to a trivial projective representation for all $x \in X$; in this case one roughly interprets the symmetry fractionalization as corresponding to ``fractional charge'' rather than a projective representation.

\subsection{The two fractionalization classes}

In a gapless topological order there are therefore two classes to consider, corresponding to the endpoints of the topological lines ($X = \cC$) and to the defects ($X = \widehat \cC$). Throughout, $G$ denotes the microscopic 0-form symmetry, which we assume is not spontaneously broken.

Consider first the symmetry fractionalization of the endpoints of the topological lines, obtained by taking $X = \cC$. The corresponding fractionalization class is therefore
\begin{equation}\label{eq:alpha_class}
    \alpha \in \cH^2(G, \Inv(\widehat{\cC})). 
\end{equation}
A classic example is obtained by gauging a central subgroup of a 0-form symmetry, as in the $\ZZ_2$ spin liquid discussed above. Consider a QFT with no 1-form symmetries and a 0-form symmetry $\widetilde G$ (with faithful action on local operators) that is a central extension of $G$ by a finite Abelian group $\widehat{A}$,
\begin{equation}\label{eq:central_extension}
    1 \to \widehat{A} \to \widetilde{G} \to G \to 1,
\end{equation}
with extension class $\alpha \in \mathcal{H}^2(G, \widehat{A})$. Gauging $\widehat{A}$ yields a QFT with 0-form symmetry $G$ and 1-form symmetry $A$, with a \emph{mixed anomaly} between the two given by $\alpha$~\cite{On_gauging_finite_subgroups, anomalies_and_symmetry_fractionalization}.

Note that, as the more systematic discussion in Appendix~\ref{app:symmetry_fractionalization} makes clear, the class $\alpha \in \cH^2(G, \Inv(\widehat{\cC}))$ is only well-defined if $G$ does not act on the preMTC $\cC$ via non-trivial automorphisms (a necessary, but not sufficient condition for this is that $G$ does not permute topological lines\footnote{In the gapped case, non-trivial braided automorphisms with trivial permutation action on lines have been referred to as ``soft symmetries''~\cite{Soft_symmetries}.}). However, the projective representation class $[\alpha_a] \in \mathcal{H}^2(G, \mathrm{U}(1))$ carried by the endpoint of a topological line $a$ that is not permuted by $G$ remains well-defined even when this condition fails, as in the gapped case \cite{symmetry_fractionalization_defects_gauging} (see Appendix~\ref{app:symmetry_fractionalization_class_alpha}).

Consider now the symmetry fractionalization of the defects, obtained by taking $X = \widehat{\cC}$. For example, this includes the case of the vison carrying half-integer spin in the example above. A subtlety here is that it is only well-defined for the normal subgroup $K \trianglelefteq G$ that acts totally trivially in the IR (not just on local operators), as the more systematic discussion in Appendix~\ref{app:symmetry_fractionalization} demonstrates. According to the above discussion consistency with defect fusion implies that we should obtain a class 
\begin{equation}\label{eq:beta_class}
    \beta \in \cH^2(K, \Inv(\cC)). 
\end{equation}
This class has a familiar interpretation in terms of the language of \emph{symmetry transmutation}~\cite{Symmetry_transmutation_Seiberg_2025}. If $g,h \in K$, then a UV junction of $g$ and $h$ symmetry membranes is not connected to any non-trivial membranes when mapped into the IR, and therefore can map into an IR topological line $\beta(g,h) \in \mathrm{Inv}(\cC)$. We can think that the symmetry has ``transmuted'' from a 0-form symmetry (UV) into a 1-form symmetry (IR). 

Precisely because of the overlap between the circles in Fig.~\ref{fig:topological_excitation_types}, the two fractionalization classes are not completely independent. Indeed, we can use the inclusion $\iota: K \hookrightarrow G$ to pull-back the class $\alpha$ to $K$, and the restriction of the $S$-matrix map $\varphi: \cC \to \widehat{\cC}$ of Eq.~\eqref{eq:type_II} to push forward the class $\beta$, to obtain classes in $\cH^2(K, \Inv(\widehat{\cC}))$. The two must match
\begin{equation}\label{eq:compatibility}
    \iota^*\alpha = \varphi_*\beta 
\end{equation}
Physically, transporting a line $a$ around a junction of symmetry membranes of $K$ is equivalent to transporting the junction around the defect created at the endpoint of $a$. In particular, for a type-I excitation, whose endpoint defect has trivial fusion character, $\alpha_a$ must trivialize when restricted to $K$.

For instance, in a gapped phase, $\cC$ is modular and if we require that $G$ does not act via non-trivial braided automorphisms of $\cC$ then $K = G$. Moreover, in this case $\varphi$ is an isomorphism, so that $\beta$ is completely determined by $\alpha$, and we recover the single class $\cH^2(G, \Inv(\cC))$ of the gapped classification~\cite{symmetry_fractionalization_defects_gauging, Symmetry_Fractionalization_Essin_Hermele}. At the opposite extreme, if every topological line is transparent, then $\varphi$ is trivial and the two classes decouple: $\beta$ is unconstrained, while $\alpha$ must trivialize when restricted to $K$. 

Note that it is easy to confuse the two symmetry fractionalization classes when the 1-form symmetry is invertible, as $A \cong \widehat A$. It is important to remember that they have distinct physical meanings: the class $\alpha \in \cH^2(G, \widehat A)$ describes the symmetry fractionalization of the endpoint of the topological lines, while the class $\beta \in \cH^2(K,A)$ describes the symmetry fractionalization of the defects. In the context of the gapless $\mathbb{Z}_2$ spin liquid, $\alpha$ corresponds to the PSG class, while $\beta$ is beyond PSG~\cite{PSG_XG_Wen}.

We note that the more systematic discussion in Appendix \ref{app:symmetry_fractionalization} is more general than what we have described here, since it includes the possibility for $G$ to act via non-trivial braided automorphisms of $\cC$, and $\beta$ can be generalized to data that involves the normal subgroup of symmetries that are only required to act trivially on \emph{local} operators, which could be larger than $K$. We refer to Appendix \ref{app:symmetry_fractionalization} for the details.

\subsection{Extensions}

Let us briefly describe how we expect the above considerations to extend to anti-unitary, continuous, and crystalline symmetries. We discuss more general perspectives on these cases in Appendix \ref{app:symmetry_fractionalization_extensions}.

Firstly, for anti-unitary symmetries, they always act by non-trivial (anti-unitary) automorphisms of the preMTC, so there is no well defined $\mathcal{H}^2(G, \Inv (\widehat \cC))$ invariant. Nevertheless, the projective representation of the endpoints of topological lines, valued in $\mathcal{H}^2(G, \mathrm{U}(1))$ (with non-trivial action of the anti-unitary elements of $G$ on the coefficients), is still well-defined. In particular, this means that we can identify whether or not the endpoints carry a Kramers doublet under time reversal.

In a gapless theory, anti-unitary symmetries should always be viewed as acting non-trivially in the IR, so they never appear in the group $K$. Thus, they do not give any contribution to the $\mathcal{H}^2(K, \mathrm{Inv}(\cC))$ invariant. It does not appear that there is any way to define whether or not a defect carries a Kramers doublet.

For Lie group symmetries, such as $G = \mathrm{U}(1)$, we expect that the phase factors $\omega_x(g,h)$ appearing in Eq.~\eqref{eq:projective_representation_general}, as well as the rephasing factors $\gamma_x(g)$, should be taken to be measurable cochains~\cite{XChen2013:group_cohomology}. In that case the $\cH^2(G, \mathrm{Inv}(\widehat\cC))$ and $\cH^2(K, \mathrm{Inv}(\cC))$ invariants should be viewed as valued in \emph{measurable} group cohomology, or equivalently in $H^2(\mathrm{B}G, \mathrm{Inv}(\widehat\cC))$ and $H^2(\mathrm{B}K, \mathrm{Inv}(\cC))$, where $\mathrm{B}G$ denotes the classifying space of the topological group $G$.

Finally, for crystalline symmetries, we expect that the ``Crystalline Equivalence Principle'' will carry over~\cite{classification_Topological_Crystalline}, so that the classification for a crystalline symmetry $G$ will be the same as the classification for $G$ viewed as an internal symmetry $G$ (with the caveat that orientation-reversing symmetries should be equated with anti-unitary internal symmetries). An important point is that for gapless phases, crystalline symmetries always act non-trivially in the IR, so they should not be included in $K$.

\section{Relationship with mixed state topological phases}\label{sec:relation_mixed_state}

There is an interesting relation that one can draw between the results in this paper and properties of \emph{mixed state} topological phases. First of all, note that preMTC, which organizes the 1-form symmetries of gapless topological order in (2+1)-D, is \emph{also} believed to be the structure that classifies mixed state topological phases in (2+1)-D, where it corresponds to the \emph{strong} 1-form symmetries~\cite{Ellison_2025, Sohal_2025}. Recall that a loop operator\footnote{We note that in the usual treatment of mixed state phases, the “strong 1-form symmetries” are simply loop operators constructed on the lattice that are strong symmetries of the mixed state; they do not satisfy the topological deformation property. Nevertheless, we expect that they should be viewed as genuine topological strong 1-form symmetries “in the IR”, although defining precisely what this means in mixed states is somewhat challenging.}
 $W_a$ is a strong symmetry of a density matrix $\rho$ if $W_a\rho =  d_a\rho$, and a weak symmetry if it merely commutes with it, $W_a \rho = \rho W_a$.
 
In fact, this one-to-one correspondence also extends to the case of topological phases enriched by symmetries, as argued based on a general SymTFT framework in~\cite{mixed_gapless_symtft} (see also Ref.~\cite{qi2025_symtaco}). Thus, for example, the discussion of symmetry fractionalization in Sec.~\ref{sec:symmetry_fractionalization} is also applicable to mixed states, as explored in Ref.~\cite{mixed_gapless_symtft}.

However, the relation goes beyond a one-to-one correspondence between the two classifications: there is a precise dictionary that relates the properties of gapless topological phases to the properties of mixed state topological phases. Here, we focus on the case without microscopic symmetries, motivate the dictionary with examples, and use it to translate the results of this paper. 

First, consider the (2+1)-D toric code, which can be viewed either as a zero-temperature phase of matter governed by an IR QFT (in this case a TQFT), or as a mixed state phase (which in this case contains pure states as well). The $\mathbb{Z}_2 \times \mathbb{Z}_2$ IR 1-form symmetries of the (2+1)-D toric code TQFT evidently correspond to the \emph{strong} 1-form symmetries of the mixed state phase. Meanwhile, this phase has no emergent weak 1-form symmetries, that are not strong.

Second, consider the gapless $\mathbb{Z}_2$ spin liquid, whose IR 1-form symmetry is an anomalous $\mathbb{Z}_2$ generated by the fermion line $f$. The corresponding mixed state phase is the ``fermion-decohered toric code'' described in Refs.~\cite{Wang_2025}, which possesses a corresponding strong anomalous $\ZZ_2$ 1-form symmetry. Transparency of the $f$ line in the mixed state case corresponds to the fact that no \emph{strong} 1-form symmetry braids non-trivially with it. Endability of the $f$ line, on the other hand, corresponds to the fact that it can be terminated as a \emph{weak symmetry} (the latter statement can be derived explicitly on the lattice in the fully decohered limit, and is expected to persist elsewhere in the phase with the terminated line suitably ``dressed'', analogously to Ref.~\cite{Sang_2026}). We view the fact that the $f$ line can terminate as a weak symmetry as a demonstration that $f$ is ``incoherently condensed'' in the mixed state phase.

In mixed states, we can consider point-like topological defects of the mixed state in a similar way as in the gapless case. More precisely, these are states that are locally indistinguishable from $\rho$ away from a point, but on which the strong 1-form symmetry loops $W_a$ encircling that point take eigenvalues $\lambda_a$ (not all equal to $d_a$), which again define a fusion character.

The fermion-decohered toric code also has an emergent \emph{weak} $\ZZ_2$ 1-form symmetry, generated by $m$. This weak 1-form symmetry has a non-trivial ``braiding'' with the strong 1-form symmetry. We can also terminate this weak 1-form symmetry to create a defect, as described above. We therefore identify $m$ with the type-III vison excitation, which is detected by the $f$ line, but is not the endpoint of a topological line. 

Generalizing these examples, we expect the general dictionary to take the following form. 

\begin{center}
\small
\renewcommand{\arraystretch}{1.3}
\setbox0\hbox{1-form symmetry}%
\edef\cellwidth{\the\dimexpr\columnwidth-\wd0-0.6em\relax}%
\newcommand{\cell}[2]{\parbox[t]{\cellwidth}{\raggedright #1\\#2\strut}}
\begin{tabular}{@{}l@{\hspace{0.6em}}l@{}}
\toprule
Gapless phase & Mixed-state phase \\
\midrule
1-form symmetry & Strong 1-form symmetry \\
\addlinespace[0.4em]
Defect          & Endpoint of a weak 1-form symmetry \\
\midrule
Type-I   & \cell{Endpoint of a strong 1-form symmetry,}{ endable as weak (``incoherent condensate'')} \\
\addlinespace[0.6em]
Type-II  & \cell{Endpoint of a strong 1-form symmetry,}{non-transparent} \\
\addlinespace[0.6em]
Type-III & \cell{Endpoint of a weak 1-form symmetry,}{detected by a transparent strong one} \\
\bottomrule
\end{tabular}
\end{center}

Note that mixed states therefore also satisfy a generalized modularity: a strong 1-form symmetry must have non-trivial braiding with either a strong or a weak 1-form symmetry, while a weak 1-form symmetries must have non-trivial braiding with a strong 1-form symmetry.

Additionally, endability corresponds to the statement that a strong 1-form symmetry admits a termination under which the mixed state remains weakly symmetric. Therefore, the analogue of the Endpoint Completeness Principle reads: 

\principle{Mixed State Endpoint Completeness Principle}{In any mixed state topological phase, a strong 1-form symmetry can be terminated, at the cost of becoming weak, if and only if it is transparent to all strong 1-form symmetries.}

Let us now provide an independent argument for this principle in the mixed state case. As before, one direction is immediate: a line that can be terminated as a weak symmetry leaves the mixed state invariant and must therefore braid trivially with any strong symmetry, see Fig.~\ref{fig:endable_transparent}.  For the converse, recall from Sec.~\ref{sec:fractional_excitations_examples} that every preMTC $\cC$ can be written as $\cC = \cE'$ for a (not necessarily symmetric) fusion subcategory $\cE$ of an MTC $\cM$. We can prepare a mixed state representative of the mixed state phase described by $\cC$ by starting from the ground state of a gapped phase with MTC $\cM$ and incoherently proliferating the anyons in $\cE$. Indeed, the lines that remain strong 1-form symmetries are precisely those that braid trivially with $\cE$, namely $\cE' = \cC$. A terminated line in $\cE \cap \cC$, on the other hand, only creates anyons that are already proliferated, and therefore remains a weak symmetry. According to Eq.~\eqref{eq:proliferation_transition}, the transparent strong 1-form symmetries are given by $\cZ_2(\cC) = \cC \cap \cE$, and can therefore be terminated as weak symmetries. 

\section{Conclusion}

In this paper, we have established that just as fractionalized excitations (anyons) in gapped topological phases in (2+1)-D are described by modular tensor categories, the structure of fractionalized excitations in a \emph{gapless} system in (2+1)-D can be derived from a premodular tensor category. This shows that ``gapless topological phases'' can be studied just as systematically as gapped topological phases. We have not tried to give a precise definition of ``gapless topological phase''. However, in the case without microscopic symmetries, it should be characterized by the structure of the fractionalized excitations, i.e.\ in (2+1)-D by a premodular tensor category. See Ref.~\cite{mixed_gapless_symtft} for a more systematic definition of ``gapless topological phase'' that reduces to this definition for the case without microscopic symmetries.

\begin{acknowledgments}
We thank T. Senthil, Sahand Seifnashri, Rui Wen, Alison Warman, Sakura Schafer-Nameki, and Zurab Jashi for helpful discussions. Research at Perimeter Institute is supported in part by the Government of Canada through the Department of Innovation, Science and Economic Development and by the Province of Ontario through the Ministry of Colleges, Universities and Research Excellence. This work was supported in part by the Natural Sciences and Engineering Research Council (NSERC) of Canada, grant numbers RGPIN-2023-03467 and RGPIN-2020-04688.

\textbf{AI statement}. We acknowledge use of Claude (Fable 5.2 and Opus 5.5) and ChatGPT (6 Astra and 6.1 Sol) to assist in the development of some of the ideas, checking the manuscript and references, and drawing figures. The authors verified all AI-assisted output, and take full responsibility for all results and the manuscript.
\end{acknowledgments}

\appendix

\section{SymTFT Argument}\label{app:symtft}
In this appendix, we will situate the Endpoint Completeness Principle, as stated in the main text, in the context of the general symmetry topological field theory (SymTFT) framework~\cite{freed2024topologicalsymmetryquantumfield, kaidi2023symmetrytftsnoninvertibledefects, Gaiotto_2021, Kong_2020, Ji_2020, Apruzzi_2023} (see Ref.~\cite{pace2026symtftquantumphasesmatter} for a recent review). 

Let us briefly review the SymTFT framework. The idea is to separate the symmetry data of a QFT (its ``kinematics’’) from its dynamics in a geometric construction, known as the ``sandwich construction'': a (2+1)-D QFT with a finite symmetry is represented as a slab of a (3+1)-D TQFT, the SymTFT, bounded by a topological \emph{symmetry boundary} $\cB_{\rm sym}$, which encodes the symmetry, and a generically non-topological \emph{physical boundary} $\cB_{\rm phys}$, which encodes the dynamics. Topological operators in the bulk pushed onto the symmetry boundary become symmetry operators, and bulk operators stretched across the slab become charged operators.

In this paper, we are interested in describing (2+1)-D QFTs with 1-form symmetries described by a premodular tensor category $\mathcal{C}$. In this case, the appropriate (3+1)-D TQFT is the Crane-Yetter TQFT associated to $\mathcal{C}$~\cite{CraneYetter1993:categorical, CraneKauffmanYetter1997:state_sum}, which can also be viewed as the TQFT that encodes the topological order of the ground state of the Walker-Wang model associated to $\mathcal{C}$~\cite{WalkerWang2012:3d_TQFT}. In terms of braided fusion 2-categories, this corresponds to $\cZ_1(\Sigma \cC)$, where $\cZ_1$ denotes Drinfeld center and $\Sigma \cC$, which is a fusion 2-category, denotes the condensation completed delooping of $\cC$. So long as we choose the appropriate topological boundary for the symmetry boundary, the sandwich construction then describes a (2+1)-D theory with 1-form symmetries corresponding to $\mathcal{C}$.

The important point is that the topological lines of the bulk TQFT (i.e.\ viewed as a topological order in three spatial dimensions, the point excitations), are precisely classified by the M\"uger center of $\cC$. This makes sense because in 3 spatial dimensions, point particles can only be bosons or fermions and cannot have any non-trivial braiding statistics. Any non-transparent topological line remains confined to the symmetry boundary and cannot penetrate into the bulk.

Now, suppose that these bulk topological lines can also terminate (in a non-topological way) on the physical boundary, giving rise to an operator of the (2+1)-D QFT. This is an example of something referred to in the SymTFT literature as a ``generalized charge''~\cite{Bhardwaj_2024_Generalized_charges_I, Bhardwaj_2025_Generalized_charges_II}. This terminatability would imply that all the transparent topological lines of the (2+1)-D QFT are endable.

The problem is that without some information about the nature of the physical boundary, one cannot conclude that all bulk topological lines are actually terminatable on the physical boundary in this way (that is, some generalized charges might not actually exist as operators in the QFT). For example, consider the case where $\cC = \mathrm{Rep}(\mathbb{Z}_2)$. Then the (3+1)-D TQFT topological order is the (3+1)-D toric code, with the $m$ condensed boundary on the symmetry boundary. We could also imagine taking the physical boundary to also be a gapped $m$ condensed boundary. In this case, the bulk $e$ topological line \emph{cannot} terminate on the physical boundary, as this would be in contradiction with the $m$ condensation on the boundary. Physically, this is because in this case the sandwich construction is actually describing a (2+1)-D TQFT with the topological order of the toric code. In this case, the $\mathrm{Rep}(\mathbb{Z}_2)$ 1-form symmetry is embedded into a larger 1-form symmetry, which is modular, preventing endability.

The obvious objection to this example is that the actual 1-form symmetry of the (2+1)-d QFT is larger than $\cC$, whereas the Endpoint Completeness Principle is based on the assumption that $\cC$ is the complete faithful 1-form symmetry of the QFT. Imposing this requirement amounts to requiring that the ``condensable algebra'' associated to the physical boundary~\cite{xu2024etalealgebrasbosonicfusion, Decoppet_2024, wen2025topologicalholography21dgapped, Bhardwaj_2026_gapless_phases} is trivial\footnote{To argue for this, note that mathematically, a condensable algebra in a (3+1)-D TQFT induces a topological interface to another TQFT, which when combined with the symmetry boundary described by a fusion 2-category $\mathcal{C}$, one can use to define a functor $F : \mathcal{C} \to \mathcal{C}_{\mathrm{IR}}$ where $\mathcal{C}_{\mathrm{IR}}$ is another fusion 2-category that describes the combined boundary~\cite{Antinucci_2508}. If we start from the condensable algebra that characterizes the physical boundary, we wish to interpret $\mathcal{C}_{\mathrm{IR}}$ as the actual symmetry of the QFT. Therefore, faithful complete action requires that $F$ is an equivalence of fusion 2-categories, which implies that the condensable algebra is trivial. We do not claim that this is a rigorous argument since one would need to establish the physical interpretation of $\mathcal{C}_{\mathrm{IR}}$.}.

Therefore, the Endpoint Completeness Principle can be viewed as a special case of the following more general hypothesis:

\begin{quote}
If the condensable algebra of the physical boundary is trivial, then all bulk topological operators can terminate on the boundary.
\end{quote}

Indeed, this hypothesis seems to be lurking in the background in much of the literature on SymTFT. For example, Ref.~\cite{Bhardwaj_2026_gapless_phases} states a ``physically motivated'' requirement on the physical boundary of the SymTFT that all bulk operators can terminate on the boundary, in a context in which the condensable algebra is also assumed to be trivial. Similar formulations can be found in other works such as Ref.~\cite{Hasse}. 

We emphasize, however, that the hypothesis appears to be a highly non-trivial statement that does not follow from any other axioms of SymTFT. If it is indeed true, it is revealing a profound ``completeness principle'' about quantum field theories: all generalized charges that could potentially be present actually exist as operators in the QFT.

\section{Fusion characters}\label{app:fusion_characters}
In this appendix, we collect the properties of fusion characters used in Secs.~\ref{sec:fractional_excitations} and~\ref{sec:symmetry_fractionalization}. 

\subsection{Definition and basic properties}
Let $\cC$ be a preMTC with $n$ simple lines $1,a,b,\dots$. A \emph{fusion character} is a map $\lambda: \cC \to \CC$ such that
\begin{equation}\label{eq:app_fusion_character}
    \lambda_a \lambda_b = \sum_c N_{ab}^c \lambda_c,     
\end{equation}
and $\lambda_1 =1$; we denote by $\widehat \cC$ the set of fusion characters. We can view them as vectors in $\CC^n$, equipped with the inner product 
\begin{equation}
    \langle \lambda, \lambda' \rangle = \sum_{a} \bar \lambda_a\lambda_a', 
\end{equation}
where the sum runs, here and below, over the $n$ simple lines of $\cC$, and norm $\|\lambda\|^2 = \langle \lambda, \lambda \rangle$. 
\begin{proposition}\label{prop:app_basic}
    There are exactly $n$ distinct fusion characters and they form an orthogonal basis of $\CC^n$, 
    \begin{equation}\label{eq:app_orthogonality}
        \langle \lambda^{\mu}, \lambda^{\nu } \rangle  = \delta_{\mu \nu} \|\lambda^{\mu}\|^2.
    \end{equation}
    Moreover, every fusion character satisfies $\lambda_{\bar a} = \bar\lambda_a$ and $|\lambda_a| \leq d_a$.
\end{proposition}
\begin{proof}
    Consider the matrix $N_a$, with entries $(N_a)_{bc} = N_{ab}^c$. According to Eq.~\eqref{eq:app_fusion_character}, a fusion character is a common eigenvector of all the $N_a$, that is, $N_a \lambda = \lambda_a \lambda$. Conversely, if $N_a v = \nu_a v$ for all $a$, then $v_a = (N_a v)_1 = \nu_a v_1$, so $v \propto \nu$ and $\nu$ is a fusion character. Note that, since $d_a$ is the Frobenius-Perron eigenvalue of $N_a$, and $\lambda_a$ is also an eigenvalue of $N_a$, we have $|\lambda_a| \leq d_a$. 
    
    By associativity, commutativity and duality we have $N_a N_b = \sum_c N_{ab}^c N_c = N_b N_a$, and $N_a^\dagger = N_{\bar a}$. The $N_a$ are thus commuting normal matrices, hence simultaneously diagonalizable in an orthonormal basis of $\CC^n$, and common eigenvectors with different eigenvalues are orthogonal. Hence there are exactly $n$ fusion characters, and they are orthogonal. Lastly, since $\lambda$ is also an eigenvector of $N_a^\dagger = N_{\bar a}$, with eigenvalue $\bar \lambda_a$, we get $\lambda_{\bar a} = \bar \lambda_a$. 
\end{proof}

\subsection{The $S$-matrix map and the holonomy}
Recall from Eq.~\eqref{eq:type_II} that the $S$-matrix defines a map from the topological lines to the fusion characters, $\varphi: \cC \to \widehat \cC$, with $ \varphi(a)_b = \frac{S_{ab}}{d_a}$. Indeed, fusing two loops $b$ and $c$ encircling the line $a$ in Fig.~\ref{fig:S_matrix}(c), gives 
\begin{equation}\label{eq:app_loop}
    S_{ab} S_{ac} = d_a \sum_e N_{bc}^e S_{ae}, 
\end{equation}
so that $\varphi(a)$ defines a fusion character. Following the main text, we say a defect is a type-II fractional excitation if its fusion character is of this form, and type-III otherwise. 

There is a convenient way to characterize fusion characters of $\cC$. Given an embedding $\cC \hookrightarrow \cC'$ (or more generally, a tensor functor) of a set of lines closed under fusion, the induced pull-back, that is, the restriction of a fusion character of $\cC'$ to $\cC$, defines a fusion character of $\cC$, and, for an embedding, all fusion characters of $\cC$ can be obtained in this way.

As a special case, consider the embedding of the M\"uger center $\cZ_2(\cC) \simeq \Rep(G,z)$ into $\cC$. The induced pull-back is the restriction to the M\"uger center, which therefore defines a fusion character of $\Rep(G,z)$. These are labeled by conjugacy classes of $G$, and given by $\lambda_{r}^{[g]} = \chi_r(g)$ where $\chi_r$ is the character of the representation $r \in \Rep(G)$. Indeed, they satisfy $\chi_r(g) \chi_{r'}(g) = \sum_{r''} N_{rr'}^{r''}  \chi_{r''}(g)$, and since there are as many conjugacy classes as irreducible representations, they exhaust all characters. 

Therefore, for every fusion character of $\cC$, we can define the \emph{holonomy} $[g]$ of the defect, which labels its charge with respect to the transparent sector of the 1-form symmetry. Then, the $S$-matrix map of Eq.~\eqref{eq:type_II} and the holonomy fit in the exact sequence
\begin{equation}\label{eq:general_sequence}
    \Rep(G,z) \hookrightarrow \cC \xrightarrow{\,\varphi\,} \widehat \cC \twoheadrightarrow \Cl(G),
\end{equation}
where $\Cl(G)$ is the set of conjugacy classes of $G$, which generalizes Eq.~\eqref{eq:Abelian_sequence}. Exactness at $\cC$ means that $\varphi(a) = \varphi(a')$ if and only if $\bar a \times a'$ contains a transparent line, so that $\im\varphi$ is the set of lines modulo fusion with the M\"uger center, while surjectivity of the holonomy map means that every conjugacy class is realized by some fusion character. Exactness at $\widehat \cC$ means that a fusion character is type-II iff it has trivial holonomy. 

\begin{proposition}\label{prop:app_holonomy}
    A fusion character is type-II if and only if its holonomy is trivial. 
\end{proposition}
\begin{proof}
    The implication is clear. To see the converse, let us assume that $\lambda$ restricts to a trivial conjugacy class over the M\"uger center, and consider the following vector in $\CC^n$
    \begin{equation}
        u_b = \frac{1}{D^2}\sum_a d_{a} S_{ab} = \sum_a \frac{d_a^2}{D^2} \varphi(a)_b
    \end{equation}
    where $D^2 = \sum_a d_a^2$. This vector has the property that $u_b = d_b$ if $b$ is transparent and vanishes otherwise. Indeed, writing Eq.~\eqref{eq:app_loop} as $S_{ab}S_{cb}= d_b  \sum_eN_{ac}^eS_{eb}$ and using $\sum_a d_a N_{ac}^e = d_c d_e$, we get $ S_{cb} \sum_a d_a S_{ab} = d_b d_c \sum_ad _a S_{ab}$ for all $c$. Therefore, if $\sum_a d_a S_{ab} \neq 0$ then $S_{cb} = d_b d_c$ for all $c$. 
        
    Now, if $\lambda$ is a fusion character with trivial holonomy which is not type-II, it must be orthogonal to every $\varphi(a)$, hence to $u$. However, this is not possible since $\langle\lambda, u \rangle = \sum_b \bar \lambda_b u_b = \sum_{r \in \cZ_2(\cC)} d_r^2 \neq 0$. 
\end{proof}
Therefore, type-III fractional excitations exist if and only if the M\"uger center is non-trivial. In particular, in an MTC every fusion character is type-II.

\subsection{The hypergroup of fusion characters}

In this section, we show that the fusion characters of a preMTC always form a \emph{hypergroup}~\cite{Burnside_type_results_Burciu_Palcoux}, as anticipated in Sec.~\ref{sec:symmetry_fractionalization_hypergroup}. To this end, we need to define a product and involution, and to show that the coefficients of the product are non-negative and normalized. 

First, the product is given by the point-wise multiplication of the normalized loop eigenvalues $\lambda^\mu_a/d_a$. Indeed, since the fusion characters form a basis, we can always write
\begin{equation}\label{eq:app_star_product}
    \frac{\lambda_a^{\mu}}{d_a} \frac{\lambda_a^{\nu}}{d_a}= \sum_\rho p_{\mu\nu}^\rho \frac{\lambda_a^{\rho}}{d_a},
\end{equation}
for every line $a$. We denote this point-wise product by 
\begin{equation}
    \mu \star \nu  = \sum_\rho p_{\mu\nu}^\rho \rho. 
\end{equation}
The product $\star$ is commutative and associative, with unit given by the trivial defect, $\lambda_a^1 = d_a$ for all $a$. 

On type-II fusion characters, i.e.\ those in the image of $\varphi$, the product $\star$ is nothing but the fusion of the corresponding lines. Indeed, by Eq.~\eqref{eq:app_loop} we have
\begin{equation}\label{eq:app_star_type_II}
    \frac{\varphi(a)_c}{d_c} \frac{\varphi(b)_c}{d_c} = \sum_e \frac{d_e}{d_a d_b} N_{ab}^e \frac{\varphi(e)_c}{d_c},
\end{equation}
that is $\varphi(a) \star \varphi(b) =  \sum_{c} p_{ab}^c \varphi(c) $, where $p_{ab}^c = \frac{d_c}{d_a d_b} N_{ab}^c$. 

Then, given a defect $\mu$, we define its \emph{anti-defect} $\bar \mu$ as the fusion character $\lambda_a^{\bar\mu} = \bar\lambda_a^{\mu}$. Multiplying Eq.~\eqref{eq:app_star_product} by $d_a^2$, summing over $a$, and using orthogonality of the characters, one finds that $p_{\mu\nu}^1 > 0$ if and only if $\nu = \bar \mu$. 

Lastly, to establish that $\star$ defines a hypergroup over $\widehat \cC$, it only remains to show that the coefficients $p_{\mu\nu}^\rho$ are normalized and non-negative~\cite{Structure_constants_premodular_Burciu}.
 
\begin{lemma}
    The fusion characters of a preMTC form a hypergroup under $\star$. 
\end{lemma}
\begin{proof}
     The normalization follows from setting $a = 1$ in Eq.~\eqref{eq:app_star_product}. To show that the coefficients are non-negative, we must explicitly use that $\cC$ is a preMTC. Consider an embedding of $\cC$ into a MTC $\cM$, $\cC \hookrightarrow \cM$ (for instance, into its Drinfeld center~\cite{muger2003structure, drinfeld2010braided}). Then, every fusion character of $\cC$ can be obtained by restricting a fusion character of $\cM$ to $\cC$. Since $\cM$ is modular, all its characters are type-II and therefore satisfy Eq.~\eqref{eq:app_star_type_II}, that is
    \begin{equation}
        \frac{\varphi_\cM(x)_a}{d_a} \frac{\varphi_\cM(y)_a}{d_a} = \sum_z \frac{d_z}{d_x d_y} N_{xy}^z \frac{\varphi_\cM(z)_a}{d_a},
    \end{equation}
    where $x,y,z$ are lines of $\cM$, $N_{xy}^z$ are the fusion coefficients in $\cM$ and $\varphi_\cM$ is the $S$-matrix map in $\cM$. Now, choose $x$ and $y$ such that $\varphi_\cM(x)$, and $\varphi_\cM(y)$ restrict to $\mu$ and $\nu$. Then, restricting $a$ to lines of $\cC$, we find 
    \begin{equation}
        p_{\mu \nu}^\rho = \sum_{\varphi_\cM(z)= \rho}\frac{d_z}{d_x d_y} N_{xy}^z \geq 0.
    \end{equation}
    where the sum runs over all simple lines $z$ of $\cM$ such that when we restrict the fusion character $\varphi(z) \in \widehat \cM$ to $\widehat \cC$, we obtain $ \rho \in \widehat \cC$. 
\end{proof}

Lastly, we define the notion of invertible fusion character. We say that a fusion character $\mu$ is \emph{invertible}, if $\mu \star \bar \mu = 1$. The following characterization is used in Sec.~\ref{sec:symmetry_fractionalization}. 
\begin{proposition}
    The following are equivalent
    \begin{enumerate}
        \item $\mu$ is invertible. 
        \item $|\lambda^\mu_a| = d_a$ for all $a$. 
        \item $\lambda^\mu _a/ d_a~ \lambda_b^\mu/d_b = \lambda^\mu_c/d_c $ whenever $N_{ab}^c \neq 0$. 
    \end{enumerate}
\end{proposition}
\begin{proof}
    (1)$\Leftrightarrow$(2)~$\mu \star \bar \mu  =1$, means that $|\lambda^\mu_a|^2 /d_a^2 =1$ for all $a$. (2)$\Rightarrow$(3)~We have $d_a d_b = |\lambda^\mu_a\lambda^\mu_b| = | \sum_c N_{ab}^c \lambda^\mu_c| \leq  \sum_c N_{ab}^c |\lambda^\mu_c| = d_a d_b$. Hence all the terms of the sum with $N_{ab}^c > 0 $ have the same phase, that of $ \lambda_a^\mu \lambda_b^\mu$. (3)$\Rightarrow$(2)~Take $b = \bar a$ and $c=1$.
\end{proof}

\subsection{Completeness of the defect spectrum}
Are all fusion characters realized by some defect? We expect that the answer is yes, and in this section we provide an argument based on two assumptions. Let us denote by $\cD \subseteq \widehat \cC$ the set of fusion characters carried by some defect, which always contains the trivial one. We say that the 1-form symmetry is \emph{faithful} if every non-trivial simple topological line $a$ is detected by at least one defect in $\cD$, that is $\lambda_a^\mu \neq d_a$ for some $\mu \in \cD$. Additionally, we say that $\cD$ is \emph{$\star$-closed} if $\rho \in \cD$ whenever $p_{\mu \nu}^\rho > 0$ for some $\mu, \nu \in \cD$. 

The following result establishes that faithfulness of the 1-form symmetry and $\star$-closure are sufficient conditions to have a complete defect spectrum, that is, $\cD = \widehat \cC$. 

\begin{theorem}\label{thm:app_faithful}
    If the 1-form symmetry $\cC$ is faithful and $\cD$ is $\star$-closed, then $\cD = \widehat \cC$. In other words, every fusion character is realized by some defect.
\end{theorem}
\begin{proof}
     Consider 
\begin{equation}
    P(a) = \frac{1}{|\cD|} \sum_{\mu \in \cD} \frac{\lambda^\mu_a}{d_a}.
\end{equation}
Note that $P(1) = 1$ and $|P(a)| \leq 1$, with equality if and only if $\lambda^\mu_a = d_a$ for all $\mu \in \cD$, i.e.\ if $a$ is not detected by $\cD$. Faithfulness is therefore equivalent to $|P(a)| < 1$ for $a \neq 1$. Thus, as $k \to \infty $, we have $P(a)^{k} \to \delta_{a1}$. Since $\star$-closure implies that every power, and hence the limit, is spanned by fusion characters in $\cD$, and we have the unique representation 
\begin{equation}
    \delta_{a1} = \sum_{\mu \in \widehat \cC} \frac{\lambda_a^\mu}{\|\lambda^\mu\|^2}, 
\end{equation}
we conclude that $\cD = \widehat \cC$. 
\end{proof}

\section{Gapless $\mathbb{Z}_2$ spin liquid with vison carrying half-integer spin under $\mathrm{SO}(3)$}\label{app:vison_projective_rep_SO3}

In this appendix, we construct a model of a gapless $\mathbb{Z}_2$ spin liquid in which an $\mathrm{SO}(3)$ symmetry acts on the microscopic degrees of freedom, but the gapped vison carries half-integer spin, i.e.\ a projective representation of $\mathrm{SO}(3)$.

We start from a fermionic lattice model with three fermionic modes $c_1, c_2, c_3$ on each site, which transform in the spin-1 representation of $\mathrm{SO}(3)$. We then take an $\mathrm{SO}(3)$-invariant Hamiltonian which does not couple different species, and such that each of the three species forms a $p+ip$ superconductor. 

The claim is that in this model, a fermion parity flux will carry half-integer spin~\cite{Yao_1010}. To see this, note that for each species, the fermion parity flux binds a Majorana zero mode~\cite{Kitaev_2006}, with corresponding Majorana operator $\gamma_i$. The $\gamma_i$'s must transform under a spin-1 representation of $\mathrm{SO}(3)$. Hence, the generators of the $\mathrm{SO}(3)$ action on the internal degrees of freedom of the flux can be written as
\begin{equation}
    s^\alpha = -\frac{1}{4} \sum_{ij} S_{ij}^\alpha \gamma_i \gamma_j,
\end{equation}
where $S^\alpha_{ij}$ are the matrix elements of the generators of the 3-dimensional representation of $\mathrm{SO}(3)$. Indeed, we have
\begin{equation}
    [s^\alpha, \gamma_i] = \sum_j S_{ij}^\alpha\gamma_j,
\end{equation}
where we used that $\{ \gamma_i , \gamma_j\} = 2\delta_{ij}$. Moreover, since $(s^\alpha)^2 = \tfrac{1}{4}$, one finds that
\begin{equation}
    \exp(i \theta s^\alpha) = \cos(\theta/2) ~\mathbb{I} + i \sin(\theta/2)~2s^\alpha.
\end{equation}
Hence, we see that $\exp(2\pi i s^\alpha) = -\mathbb{I}$, while the $\pi$ rotations $\exp(i \pi s^x)$, $\exp(i \pi s^y)$, and $\exp(i \pi s^z)$ all anti-commute with each other. These are the signatures of a half-integer spin projective representation of $\mathrm{SO}(3)$.

Now, let us stack the fermionic model as described above with three $p-ip$ superconductors to cancel the chirality, plus a gapless fermion, all of which are uncharged under $\mathrm{SO}(3)$. Thus, the property that the fermion parity flux carries half-integer spin will remain. Finally, we gauge fermion parity, giving a theory with the same IR dynamics as the gapless $\mathbb{Z}_2$ spin liquid we have been considering throughout the paper. However, the gapped flux excitation now carries half-integer spin under $\mathrm{SO}(3)$.

\section{General Theory of Symmetry Fractionalization in (2+1)-D}\label{app:symmetry_fractionalization}

In this appendix, we describe the general theory of symmetry fractionalization in (2+1)-D. 

\subsection{The classification}

Given a microscopic 0-form symmetry $G$, what mathematical object describes the most general interplay between $G$ and the emergent 1-form symmetry $\cC$? The SymTFT framework provides a sharp answer. In this formalism, the input symmetry fixes a topological order in one higher dimension, the SymTFT, while all the information about a given phase resides in the choice of the physical boundary. In turn, each physical boundary singles out a \emph{condensable algebra} of the SymTFT, which describes all the ways in which bulk operators of the SymTFT can end \emph{topologically} on it.

For a 0-form symmetry $G$, the SymTFT is given by (3+1)-D $G$ gauge theory and its condensable algebras have been classified~\cite{xu2024etalealgebrasbosonicfusion, Decoppet_2024, wen2025topologicalholography21dgapped, Bhardwaj_2026_gapless_phases}: each one is specified by two subgroups $N \trianglelefteq H\leq G$ and an \emph{$H$-crossed braided fusion category} with support $N$~\cite{drinfeld2010braided}
\begin{equation}\label{eq:H_crossed_braided}
    \cB = \bigoplus_{n\in N} \cB_n
\end{equation}
Physically, $H$ is the unbroken symmetry of the phase and $N$ describes the symmetries in $H$ that act trivially on the local operators of the theory. Regarding $\cB$, roughly speaking $\cB_n$ is the set of topological lines on which the $n$ membrane can end, the \emph{fluxes} of $n$. In particular, $\cB_1 = \cC$ describes the 1-form symmetry of the phase.

In what follows, we unpack the data of $\cB$ and discuss its physical meaning to obtain the general theory of symmetry fractionalization in (2+1)-D. 

\subsection{The 2-groups of a preMTC}

Since $\cB_1 = \cC$, we can view $\cB$ as an \emph{extension} of $\cC$ by the symmetry~\cite{Fusion_categories_homotopy_theory_ENO}: it specifies how each symmetry in $H$ acts on the lines of $\cC$, and which fluxes each symmetry in $N$ adds to them. In order to formulate this precisely, we need to introduce the two \emph{2-groups} associated to a preMTC $\cC$, namely $\underline{\Aut}(\cC)$ and $\underline{\Pic}(\cC)$~\cite{Fusion_categories_homotopy_theory_ENO}. For our purposes, a 2-group $\underline{\cG}$ is a group whose elements can be related by isomorphisms~\cite{2_groups_Baez_Lauda, 2_group_global_symmetries_Benini_Cordova_Hsin}. Its data include the group $\cG = \pi_0(\underline{\cG})$ of its elements up to isomorphism, and the Abelian group $\pi_1(\underline{\cG})$ of the automorphisms of the unit element, on which $\cG$ acts by conjugation. 

The elements of $\Aut(\cC)$ are the braided autoequivalences of $\cC$ (up to isomorphism). Physically, they are the possible actions of a symmetry membrane on the lines that cross it. On the other hand, the automorphisms of the trivial action form the Abelian group of invertible fusion characters, 
\begin{equation}
       \pi_1(\underline{\Aut}(\cC)) = \Inv(\widehat{\cC})
\end{equation}
Indeed, such an automorphism multiplies each line $a$ by a phase $\eta_a \in \mathrm{U}(1)$ compatibly with fusion, that is, $\eta_a \eta_b = \eta_c$ whenever $N_{ab}^c > 0$, which is precisely the condition for $\lambda_a = d_a \eta_a$ to be an invertible fusion character (see Appendix~\ref{app:fusion_characters}). 

The elements of $\Pic(\cC)$ are the invertible modules over $\cC$ (up to isomorphism). Physically, they are the possible sets of fluxes of a symmetry membrane; for instance, $\cB_n \in \Pic(\cC)$ and $\cC = \cB_1$ is the unit in $\Pic(\cC)$. The automorphisms of the unit $\cC$ form the group of Abelian lines of $\cC$
\begin{equation}
       \pi_1(\underline{\Pic}(\cC)) = \Inv(\cC)
\end{equation}
Indeed, such an automorphism is an invertible map $F$ from $\cC$ to itself such that $F(a\times b) = a \times F(b)$; hence $F(a) = a \times F(1)$, where the line $F(1)$ is Abelian.

The two 2-groups are related by a \emph{2-group homomorphism}, $\underline{\Phi} : \underline{\Pic}(\cC) \to \underline{\Aut}(\cC)$~\cite{Fusion_categories_homotopy_theory_ENO, Picard_crossed_module_Davydov_Nikshych}. Roughly speaking, a homomorphism of 2-groups specifies how to map the elements and isomorphisms of one 2-group to those of the other, but it needs to respect the product only up to isomorphisms, which it also specifies (see Ref.~\cite{2_groups_Baez_Lauda} for the precise definitions). For our purposes, we will only need that $\underline{\Phi}$ induces group homomorphisms on $\pi_0$ and $\pi_1$, 
\begin{equation}
    \Phi: {\Pic}(\cC) \to {\Aut}(\cC), \qquad  \varphi : \Inv(\cC) \to \Inv(\widehat \cC). 
\end{equation}
Physically, $\Phi$ is the action that the fluxes of a symmetry membrane induce on the lines of $\cC$ (and their fusion vertices) when these are taken around them. Similarly, $\varphi$ describes how the invertible fluxes of the trivial symmetry membrane act on the lines of $\cC$; that is, it is the restriction of the $S$-matrix map of Eq.~\eqref{eq:type_II} to the Abelian lines. 

Let us illustrate these maps with the two extreme cases. First, if $\cC$ is modular, $\underline \Phi$ is an equivalence, so that $\Phi$ and $\varphi$ are both isomorphisms. Second, if every line is transparent, $\Phi$ and $\varphi$ are trivial maps. For instance, if $\cC = \sVec = \{1, f\}$, as in the gapless $\ZZ_2$ spin liquid, then~\cite{Braided_Picard_groups_Davydov_Nikshych}
\begin{equation}
    \Aut(\sVec) = 1, \qquad   \Pic(\sVec) = \ZZ_2. 
\end{equation}
In the latter, the non-trivial element is a module with a single line $\sigma$, which fuses as
\begin{equation}
    f\times \sigma = \sigma, \qquad \sigma \times \sigma  = 1 + f. 
\end{equation}
Physically, $\sigma$ is the symmetry flux that binds a Majorana zero mode.

\subsection{The symmetry fractionalization classes}

We can now formulate precisely how each symmetry in $H$ acts on $\cC$, and which  fluxes each symmetry in $N$ adds to them. An $H$-crossed braided fusion category $\cB$ with support $N$ and $\cB_1=\cC$ determines, in particular, two 2-group homomorphisms~\cite{xu2024etalealgebrasbosonicfusion, Fusion_categories_homotopy_theory_ENO}
\begin{equation}
    \underline{\rho}:\underline H\rightarrow\underline{\Aut}(\cC),
     \qquad 
    \underline{\kappa}:\underline N\rightarrow\underline{\Pic}(\cC),
\end{equation}
where $\underline H$, $\underline N$ denote $H$, $N$ viewed as 2-groups, whose only isomorphisms are the identities. These data are subject to the requirement that the following diagram commutes
\begin{equation}
\begin{array}{ccc}
\underline N & \xrightarrow{\ \underline{\kappa}\ } & \underline{\Pic}(\cC)\\[2pt]
{\scriptstyle\iota}\big\downarrow && \big\downarrow{\scriptstyle\underline{\Phi}}\\[2pt]
\underline H & \xrightarrow{\ \underline{\rho}\ } & \underline{\Aut}(\cC), 
\end{array}
\end{equation}
where $\iota:N\hookrightarrow H$ is the inclusion.

Let us unpack what these data represent. As discussed above, a 2-group homomorphism induces a group homomorphism on $\pi_0$\footnote{Note that the induced homomorphism on $\pi_1$ is trivial here, since $\pi_1(\underline H)$ and $\pi_1(\underline N)$ are trivial.}, but it needs to respect the product only up to isomorphisms. Accordingly, $\underline \rho$ specifies a group homomorphism $\rho: H \to \Aut(\cC)$, where $\rho(h)$ is the action of the $h$ membrane on the lines, and also for each $g,h \in H$, an isomorphism $\underline \rho(g) \otimes \underline \rho(h) \simeq \underline \rho(gh)$. These isomorphisms define an element of a \emph{torsor} over $\cH^2_\rho(H,\Inv(\widehat \cC))$ where $H$ acts on the coefficients through $\rho$\footnote{Given $\rho$, any two choices of the isomorphisms $\underline \rho(g) \otimes \underline \rho(h) \simeq \underline \rho(gh)$ can only differ by an automorphism of $\underline \rho(gh)$, that is, an invertible fusion character. Associativity of $\underline \rho(g) \otimes \underline \rho(h) \otimes \underline \rho(k)$ makes it a 2-cocycle, and we can always redefine the isomorphisms by an automorphism of each $\underline \rho (g)$. Hence, given $\rho$, any two choices of these isomorphisms differ by an element of $\cH^2_\rho(H,\Inv(\widehat \cC))$. }. Similarly, $\underline\kappa$ specifies a group homomorphism $\kappa:N \to \Pic(\cC)$, where $\kappa(n) = \cB_n$ is the set of fluxes of the $n$ membrane, and an element of a torsor over $\cH^2_{\rho}(N,\Inv(\cC))$. 

In order to have well-defined fractionalization classes, we assumed in the main text that $\rho$ is trivial. Defining $K = \ker \kappa$, we therefore obtain the following two classes
\begin{equation}
    \alpha \in \cH^2(H,\Inv(\widehat \cC)), \qquad  \beta \in \cH^2(K,\Inv(\cC))
\end{equation}
(in these cases, since the image of the group homomorphism into $\pi_0$ of the respective 2-groups is trivial, these data are actually defined absolutely, not just as a torsor).
Commutativity of the square imposes two constraints. On $\pi_0$, we find that $\rho(n) = \Phi(\kappa(n))$ for each $n \in N$, which is automatically satisfied inside $K = \ker \kappa$ for $\rho$ trivial. On the classes, we instead find the non-trivial constraint given in Eq.~\eqref{eq:compatibility} in the main text, 
\begin{equation}\label{eq:constraint_fractionalization_class}
    \iota^* \alpha=\varphi_*\beta, 
\end{equation}
where $\iota: \kappa \hookrightarrow H$ is the inclusion.

In the more general case, for non-trivial $\rho$ and $\kappa$, we have the $\pi_0$ constraint, $\rho(n) = \Phi(\kappa(n))$ for each $n \in N$, and a constraint in the isomorphism classes, analogous to Eq.~\eqref{eq:constraint_fractionalization_class}. It is an interesting direction for further work to explore the physical consequences of non-invertible fluxes and actions on examples. 

\subsection{Projective representation}
\label{app:symmetry_fractionalization_class_alpha}
In fact, the projective representation carried by the endpoint of a topological line $a$, described by a class in $\mathcal{H}^2(H, \mathrm{U}(1))$, is still well-defined even if $H$ acts via a non-trivial braided automorphism of $\mathcal{C}$, as long as $a$ does not get permuted into a different topological line. 

To see this, assume for simplicity that we have taken a skeletal representation of $\mathcal{C}$~\cite{2_groups_Baez_Lauda}. The 2-group homomorphism $\underline{\rho} : \underline{H} \to \underline{\mathrm{Aut}}(\mathcal{C})$ defines for each $g \in H$, a braided automorphism $\rho_g$ of $\mathcal{C}$, and for each $g,h \in H$ a natural isomorphism $\eta_{g,h} : \rho_g \circ \rho_h \to \rho_{gh}$. In particular, this defines for each object $a$ an isomorphism
\begin{equation}
    (\eta_{g,h})_a : a \to a.
\end{equation}
Since $\mathrm{Hom}(a,a) \cong \mathbb{C}$, we obtain a complex number (in fact a phase, thanks to unitarity) 
$\omega_a(g,h) \in \mathrm{U}(1)$. If we demand that $\rho_g(a) = a$ for all $g \in H$, then the associativity condition on $\eta_{g,h}$ forces $\omega_a$ to be a 2-cocycle, and one can verify that two naturally isomorphic 2-group homomorphisms only change $\omega_a$ by a coboundary. Hence, we obtain a well-defined class $[\omega_a] \in \mathcal{H}^2(H, \mathrm{U}(1))$.

\subsection{Extensions}\label{app:symmetry_fractionalization_extensions}

Anti-unitary, continuous, and crystalline symmetries cannot be described via the same SymTFT approach, which assumed finite unitary internal symmetries. Nevertheless, one can fairly easily guess what the algebraic structure should be more generally. We leave a detailed derivation for future work.

\textbf{Anti-unitary symmetries}. For anti-unitary symmetries, we should generalize $\underline{\mathrm{Aut}}(\cC)$ to a larger 2-group $\underline{\mathrm{Aut}}^{\pm}(\cC)$, whose $\pi_0$ also contains anti-unitary automorphisms of $\cC$. Then we will obtain a 2-group homomorphism $\underline{\rho} : \underline{G} \to \underline{\mathrm{Aut}}^{\pm}(\cC)$. Note that anti-unitary elements of $G$ always map to non-trivial anti-unitary automorphisms of $\cC$. Therefore, we cannot define the $\cH^2(G, \mathrm{Inv}(\widehat \cC))$ invariant (except as a torsor). Nevertheless, the projective representation of endpoints of topological lines is still well-defined via an extension of the argument of Appendix~\ref{app:symmetry_fractionalization_class_alpha}. In gapless phases, anti-unitary symmetries always act non-trivially on local operators, so they should not be included in $N$.

\textbf{Continuous symmetries.} In the gapped case, the 2-group map $\underline{\rho} : \underline{G} \to \underline{\Aut}(\cC) \cong \underline{\Pic}(\cC)$ generalizes in the case of continuous $G$ to a map of topological spaces \newcommand{\B}{\mathrm{B}}
\begin{equation}
    f : \B G \to \B \underline{\Aut}(\cC),
\end{equation}
defined up to homotopy equivalence. Therefore, it is reasonable to guess that in the gapless case we will obtain maps
\begin{equation}
    f : \B G \to \B \underline{\Aut}(\cC)
\end{equation}
and
\begin{equation}
    g : \B N \to \B \underline{\Pic}(\cC).
\end{equation}
In particular, this defines homomorphisms
\begin{equation}
    \rho : \pi_0(G) \to \Aut(\cC)
\end{equation}
and
\begin{equation}
    \kappa : \pi_0(N) \to \Pic(\cC).
\end{equation}
If these have trivial image, then we obtain invariants valued in $H^2(\B G, \mathrm{Inv}(\widehat{\cC}))$ and $H^2(\B N, \Inv(\cC))$ as stated in the main text.

\textbf{Crystalline symmetries}. We expect that the Crystalline Equivalence Principle should hold, i.e.\ we just take $G$ to be the full symmetry group including crystalline symmetries and use the same algebraic data (but treating orientation-reversing symmetries like anti-unitary symmetries)~\cite{classification_Topological_Crystalline}. We will not attempt to justify this in the current work. Note that crystalline symmetries always act non-trivially on local operators in gapless phases, so they should not be included in $N$.

\bibliography{biblio}
\end{document}